\documentclass[trackchanges, twocolumn]{aastex701}

\usepackage{multirow}
\usepackage{booktabs}
\usepackage{natbib}
\usepackage{graphicx}
\usepackage{amsmath}
\usepackage{textgreek}
\usepackage{graphicx}
\usepackage{soul}
\usepackage{subcaption}
\usepackage{array}
\usepackage{tabularx}
\usepackage{float}
\usepackage{makecell}
\usepackage{color}
\usepackage{hyperref}

\begin{document}

\title{A Search for Candidate Galactic Outflows: The Case Study of Abell 2199}

\author[orcid=0009-0005-2923-9933,gname='Chandan',sname='Watts']{Chandan Watts}
\affiliation{Indian Institute of Astrophysics,II Block, Koramangala, Bengaluru 560 034, INDIA.}
\affiliation{Pondicherry University, R.V. Nagar, Kalapet, 605014, Puducherry, India}
\email[show]{chandan@iiap.res.in, chandanwatts510@gmail.com} 

\author[orcid=0000-0002-3927-5402]{Sudhanshu Barway}
\affiliation{Indian Institute of Astrophysics,II Block, Koramangala, Bengaluru 560 034, INDIA.}
\affiliation{Pondicherry University, R.V. Nagar, Kalapet, 605014, Puducherry, India}
\email{sudhanshu.barway@iiap.res.in}

\author[orcid=0000-0001-8996-6474]{Mousumi Das}
\affiliation{Indian Institute of Astrophysics,II Block, Koramangala, Bengaluru 560 034, INDIA.}
\email{mousumi@iiap.res.in}

\author[orcid=0000-0002-2363-5522]{Michael Hilker}
\affiliation{European Southern Observatory, Karl-Schwarzschild-Strasse 2, 85748 Garching bei München, Germany}
\email{mhilker@eso.org}

\author[orcid=0000-0003-2658-7893]{Francoise Combes}
\affiliation{Observatoire de Paris, LUX, College de France, CNRS, PSL University, Sorbonne University, F-75014 Paris, France}
\email{francoise.combes@obspm.fr}


\begin{abstract}
We present a study of candidate galactic outflows, driven by either active galactic nuclei (AGN) or stellar feedback in the galaxy cluster environment. Our analysis focuses on the non-relaxed galaxy cluster Abell~2199, which provides a dynamic environment to search for and characterize candidate galactic outflows and explore their possible connection to galaxy evolution. We utilize spatially resolved SDSS-MaNGA data to investigate disturbed ionized gas in 41 cluster member galaxies, selected from 102 MaNGA galaxies that themselves are a subset of 578 known cluster members. We further identify significant line-profile asymmetries and a broad H$\alpha$ emission component to refine the sample of candidate galactic outflows. We measure the asymmetry parameter ($W_{90}$) and the broad H$\alpha$ velocity width ($W_{80}$) to characterize their kinematic properties. Among the 41 galaxies, 35 show significant asymmetries, 22 exhibit a broad H$\alpha$ component and are identified as candidate galactic outflows, and 11 have reliable outflow measurements. Our analysis suggests that AGN activity is more prominent toward the cluster core, with outflow velocities and asymmetries increasing systematically from star-forming to composite to AGN-host galaxies. Additionally, we identify a population of anticorrelation galaxies that predominantly exhibit LINER-like characteristics, consistent with low momentum ionization of the surrounding medium. These results provide a case study of candidate galactic outflows in the dynamically active environment of Abell~2199. A larger sample of clusters, together with a mass- and morphology-matched field sample, will be required to establish the influence of the cluster environment on galactic outflows.
\end{abstract}


\section{Introduction} \label{sec:intro}
Galaxy clusters are massive, gravitationally bound structures in the universe that serve as rich laboratories for investigating 
the evolution of galaxies within extremely dense environments (e.g. \cite{1980ApJ...236..351D,2005RvMP...77..207V, 2006PASP..118..517B, 2012ARA&A..50..353K, 2023MNRAS.518.5260P} and many more). As these clusters accrete galaxies and galaxy groups, the individual galaxies infall towards the central regions, and their properties undergo significant transformations \citep{1980ApJ...236..351D}. This evolution is driven by various physical processes that are prevalent in the cluster environment as well as interactions with other member galaxies. Among the key mechanisms which play a major role are ram pressure stripping, where the intracluster medium (ICM) strips gas from the galaxies as it moves through it \citep{1972ApJ...176....1G}; galaxy harassment, involving high-speed and close gravitational encounters \citep{1998ApJ...495..139M}; strangulation, which refers to slowly cutting off the galaxy's fuel supply for star formation (SF) \citep{1980ApJ...237..692L}; galaxy-galaxy mergers \citep{watts_anatomy_2024} and tidal interactions \citep{watts_tale_2024}, which are more frequent in dense regions \citep{1972ApJ...178..623T, 1992ARA&A..30..705B}; active galactic nucleus (AGN) feedback, where energy and matter from supermassive black holes impact the host galaxy and its surroundings \citep{2005Natur.433..604D}; and periods of intense starburst activity driven by supernovae, which can trigger further star formation \citep{2009MNRAS.399.2183N}. Understanding these processes is important for comprehending the broader picture of galaxy evolution.
 
AGN feedback and starburst activities represent crucial mechanisms that can significantly influence the SF histories of galaxies \citep{2012ARA&A..50..455F}. AGN can drive powerful outflows of energy and matter (AGN outflows) that can either trigger SF through compression of the interstellar medium or quench it by expelling cold gas \citep{2013MNRAS.431..793Z}. Similarly, the intense periods of SF can generate outflows (SF outflows) powered by supernovae and stellar winds, which can also regulate the gas content and subsequent SF in galaxies \citep{2005ARA&A..43..769V}. These outflows, whether AGN-driven or starburst-driven, play a significant role in galaxy evolution by redistributing gas and energy. While outflows are relevant across a range of environments, their interplay with external perturbations in dense clusters makes clusters particularly valuable laboratories for studying feedback.

Previous studies have extensively investigated the presence and impact of central AGN-driven outflows in clusters, often finding evidence that they suppress SF by heating the ICM and preventing gas from cooling \citep{2007ARA&A..45..117M}. Observations with Chandra and XMM-Newton have revealed cavities and shocks in the ICM attributed to AGN activity \citep{2007ApJ...665.1057F, 2013ApJ...775..117N}. Similarly, the prevalence of starburst-driven outflows in galaxies has been explored, with some studies highlighting the contribution of starburst outflows to removing cold gas \citep{2013Natur.499..450B, 2014Natur.516...68G, 2020A&ARv..28....2V}. Multi-wavelength studies, combining optical, infrared, and X-ray data, have provided comprehensive insights into the structure and energetics of these outflows, and numerical simulations have further helped in our understanding of their effects on galaxy evolution and the ICM \citep{2016MNRAS.463.3948D}. While these studies primarily focus on internal processes (AGN/SF feedback), they contribute to the broader effort to understand how both internal and external (environmental) mechanisms shape galaxy properties within clusters.

Recent work has shed more light on the dependence of AGN activity on local and large-scale environments. AGN fraction is enhanced near the cluster core, with a higher value compared to the intermediate regions and outskirts \citep{2024MNRAS.535..217D}. This pattern is likely due to differences in the stellar mass distribution, with more massive galaxies in the center of the clusters, and is supported by simulations \citep{2024A&A...683A..57R}. Furthermore, jet-driven AGN activity is found to be dominant in galaxy groups \citep{2024ApJ...972..184P}. The role of galaxy interactions in triggering AGN has also gained attention. \citet{2021ApJ...922L..17M}  report a higher AGN fraction in the inner regions of cosmic voids, likely due to more efficient low-velocity interactions and reduced environmental suppression. This finding is supported by earlier observational studies \citep{2011MNRAS.418.2043E} and has more recently been confirmed through simulations \citep{2024MNRAS.528.5864B}. These studies emphasize that AGN activity is influenced not only by environmental density but also by the nature of galaxy interactions. It is also notable that SDSS-based studies show the AGN fraction decreases with increasing
galaxy density \citep{2004MNRAS.353..713K}, suggesting that the cluster environment may simultaneously
trigger and suppress AGN activity depending on the relevant physical scale. These results indicate that environmental interactions can influence AGN and starburst activity, particularly in regions where galaxy interactions are more efficient. This motivates searching for candidate outflows in dense cluster environments, where such environmental perturbations may be more frequent.

Understanding outflows, whether driven by SF or AGN activity, is crucial for tracing the chemical enrichment of the ICM. These can carry notable amounts of metals and energy expelled from galaxies into the vast spaces between them \citep{2001ApJ...561..521A}. Recent studies have successfully employed integral field unit (IFU) spectroscopy to probe galactic outflows by mapping the spatial distribution and kinematics of ionized gas \citep{2020AJ....159..167L, 2020MNRAS.492.4680W, 2022A&A...659A.131D, 2025arXiv250307779R}. By quantifying the contributions of SF and AGN outflows to this enrichment, we can gain a more comprehensive picture of how galaxies within clusters influence the properties of the hot gas that permeates them and, potentially, the wider cosmic web.

This work focuses on the search for candidate galactic outflows in the galaxy cluster Abell 2199, a dynamically active system that has not yet reached equilibrium \citep{2009ChA&A..33....1Y}. This cluster presents a unique opportunity to study galaxy evolution in a non-relaxed environment. Abell 2199 (z $\sim$ 0.03) is a rich cluster, hosting the giant cD galaxy NGC 6166 at its center, and it exhibits evidence of ongoing merger activity, contributing to its non-virialized state \citep{bender.etal.201}. The cluster has a virial radius of $R_{\rm vir}=2.28$~Mpc, a virial mass of $M_{\rm vir}=7.63 \times 10^{14}\,M_{\odot}$ \citep{2002AJ....124.1266R}, and a line-of-sight velocity dispersion of $\sigma=800$~km~s$^{-1}$ \citep{2006MNRAS.367.1463L}.

Abell 2199 forms a supercluster with its close neighbor Abell 2197, and detailed redshift surveys covering 95 square degrees have mapped the infall patterns of galaxies and clusters towards the center of Abell 2199 \citep{2002AJ....124.1266R}. Similar to recent studies of AGN using integral field spectroscopy, we use IFU data from the Mapping Nearby Galaxies at Apache Point Observatory (MaNGA; \cite{2015ApJ...798....7B}) survey to search for and characterize candidate SF- and AGN-driven outflows within the Abell 2199 galaxy cluster. This provides a case study of candidate outflow activity in a dynamically active cluster environment. The spatial resolution of MaNGA does not allow us to unambiguously determine the detailed geometry of the outflows. Therefore, we refer to the galaxies identified through our outflow diagnostics as candidate galactic outflows.

This paper is organized as follows: Section~2 describes the sample and data used, Section~3 details the methodology applied, Section~4 presents the analysis and results, Section~5 provides a discussion of the results, and Section~6 summarizes our key findings. Throughout the paper, we use the flat $\Lambda$CDM model with $H_0$= $70 km/s/Mpc$, ${\Omega_{m} = 0.286}$ and ${\Omega_{vac} = 0.714}$, which corresponds to a physical scale of 0.608 $kpc/{\arcsec}$ for Abell\,2199.

\section{Data and Sample Description} \label{sec:1}
\begin{figure}
    \centering
    \includegraphics[width=\linewidth]{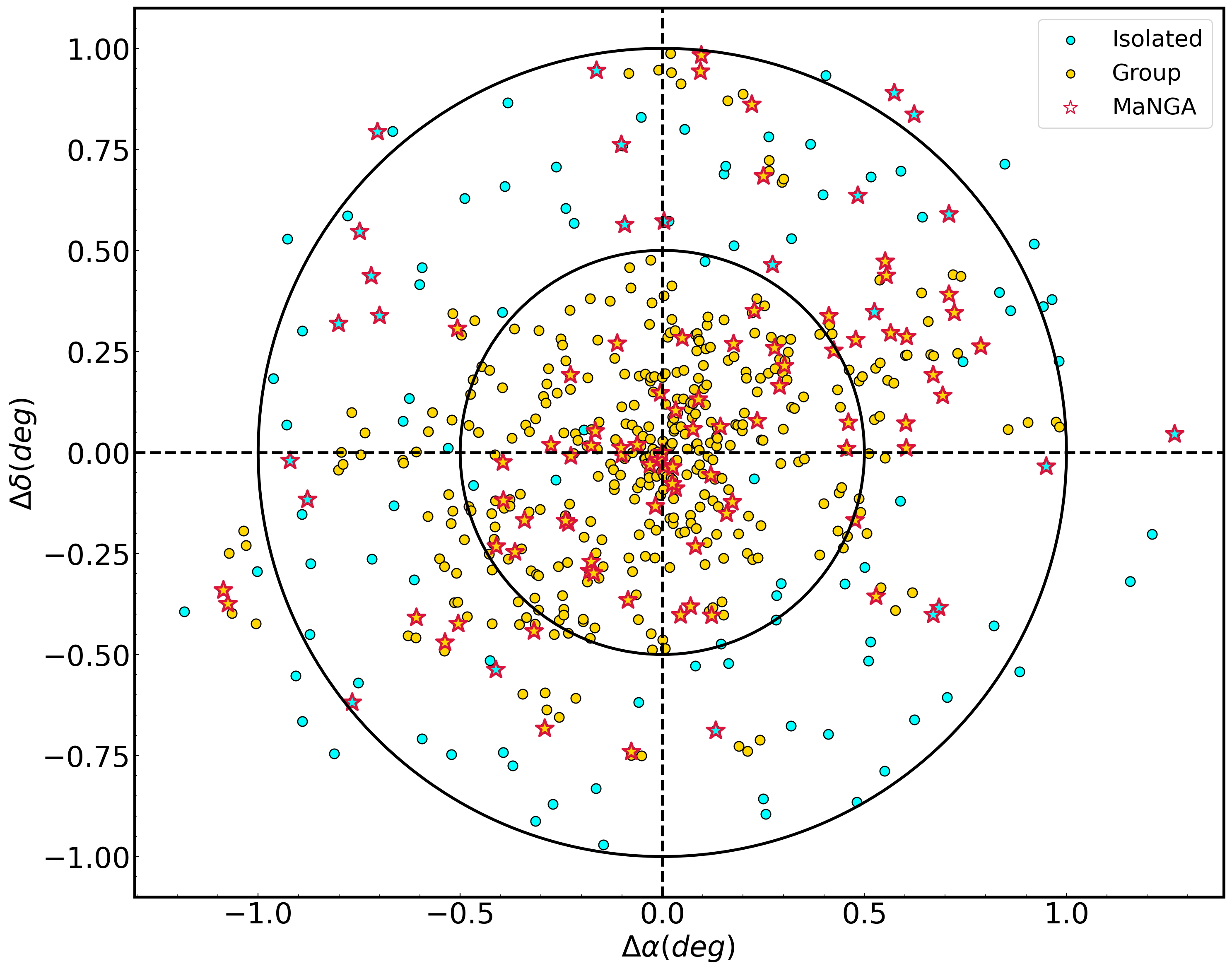}
    \caption{Projected view of Abell 2199: This figure displays 578 cluster member galaxies. Galaxies associated with  galaxy groups are marked in gold, while isolated galaxies, not belonging to any group, are marked in cyan. The 102 cluster member galaxies with available MaNGA IFU observations are indicated by red stars. The dashed lines indicate the adopted cluster center (NGC 6166), and the concentric circles correspond to projected radii of $\sim$1.1 (0.5~R$_{vir}$) and $\sim$2.2\,Mpc (R$_{vir}$).}
    \label{fig:cluster}
\end{figure}

The primary aim of this study is to search for candidate galactic outflows associated with cluster member galaxies using IFU data. To this end, we utilize the catalog presented by \cite{2017ApJ...842...88S}, which is based on a redshift survey of the nearby galaxy cluster Abell 2199 and includes spectroscopic redshift data for 2,275 galaxies.  Cluster members were identified by applying a velocity cut defined by the criterion $7000 < cz < 11000~\mathrm{km\,s}^{-1}$. This corresponds to a $\pm2.5\sigma$ ($\sigma=800$~km~s$^{-1}$) velocity cut, adopted to ensure that the sample is not contaminated by foreground and background interlopers. No additional projected radial cut from the cluster center, NGC 6166, is applied in defining the cluster-member sample. This selection resulted in a sample of 578 galaxies classified as cluster members. The catalog also provides information on galaxies identified as members of galaxy groups within the cluster, as shown in Figure~\ref{fig:cluster}.

We then cross-matched the member galaxies with the Sloan Digital Sky Survey – Mapping Nearby Galaxies at Apache Point Observatory (SDSS-MaNGA) survey. This survey includes nearly 10,000 galaxies distributed across $\sim$2700 deg$^2$, with a wavelength coverage of 360–1000 nm and a median redshift of $z \sim 0.03$. The cross-matching procedure yielded a refined sample of 102 cluster member galaxies (Figure~\ref{fig:cluster}). To obtain morphological information for these galaxies, we used the MaNGA Visual Morphology Catalog \citep{2022MNRAS.512.2222V}, which classifies galaxies based on imaging data from both SDSS and the Dark Energy Spectroscopic Instrument (DESI) Legacy Survey. Based on this catalog, we divided the galaxies into morphological subgroups: Ellipticals (E), Lenticulars (S0: S0, S0/a), Early-Type Spirals (ETS: Sa, Sab, Sb, Sbc), and Late-Type Spirals (LTS: Sc, Scd, Sd, Sdm, Sm, Im, S). Galaxies are classified as barred if their bar probability is greater than or equal to 0.5.

\begin{figure*}[htb!]
     \centering
     \begin{subfigure}[b]{0.32\textwidth}
         \centering
         \includegraphics[width=\textwidth]{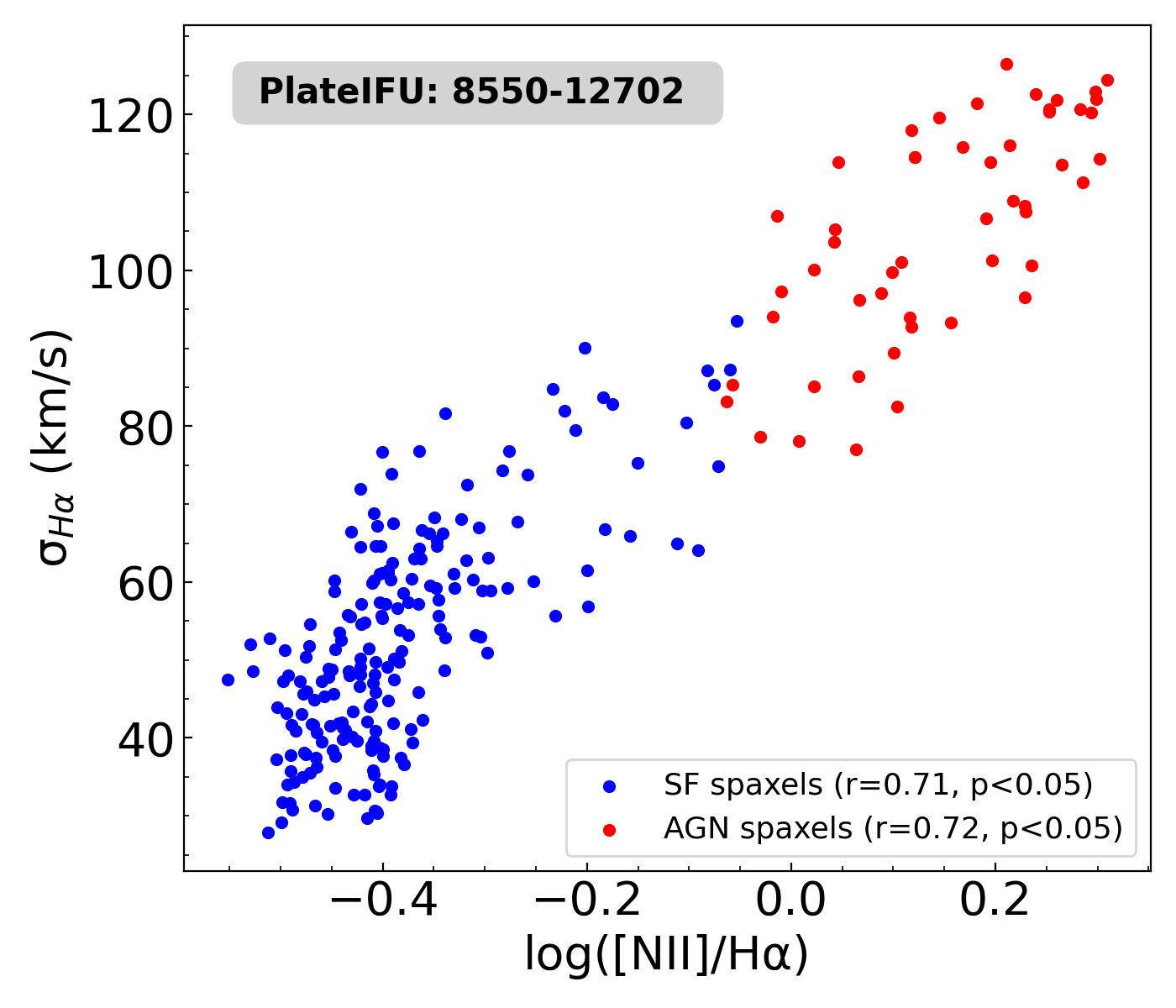}
     \end{subfigure}
     \begin{subfigure}[b]{0.32\textwidth}
         \centering
         \includegraphics[width=\textwidth]{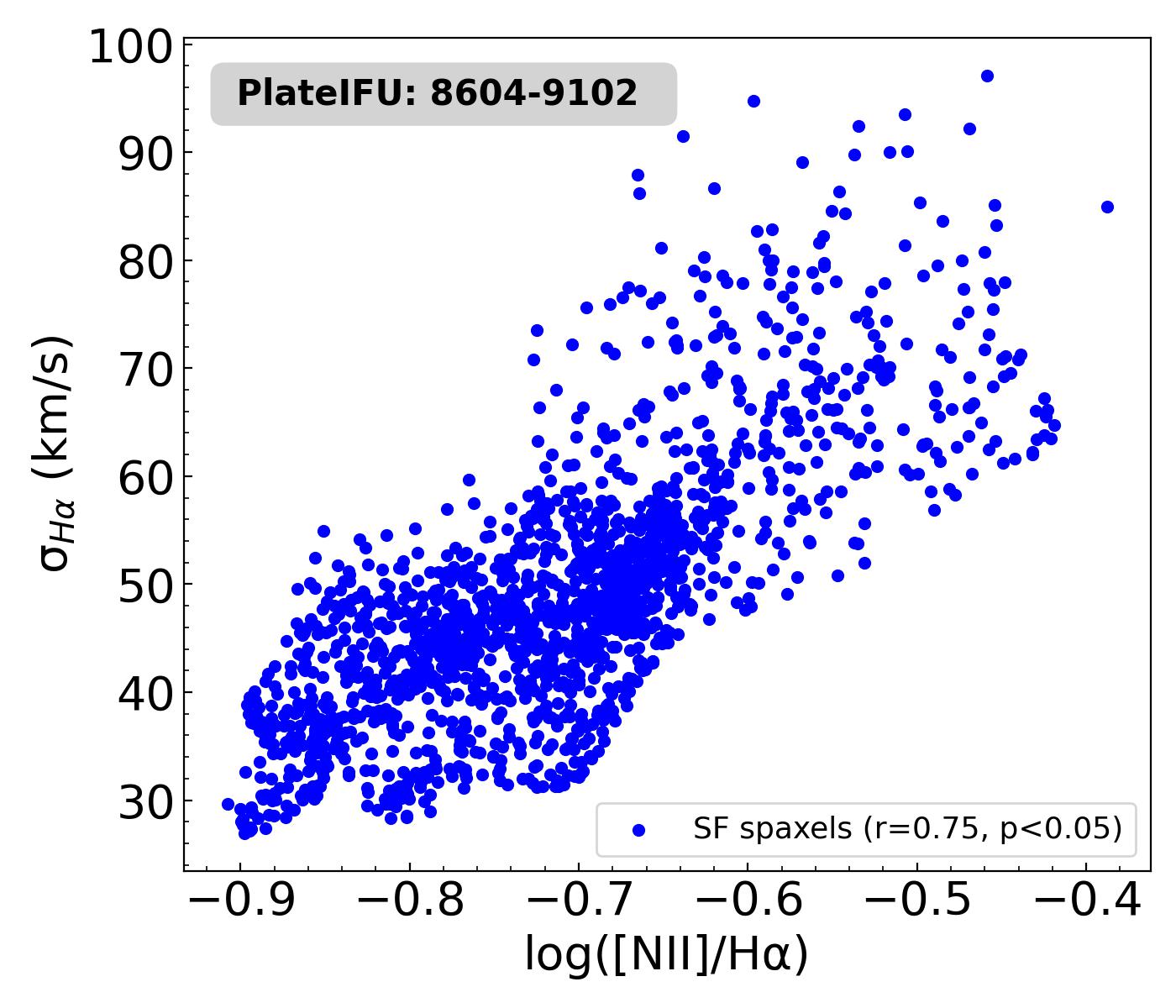}
     \end{subfigure}
     \begin{subfigure}[b]{0.32\textwidth}
         \centering
         \includegraphics[width=\textwidth]{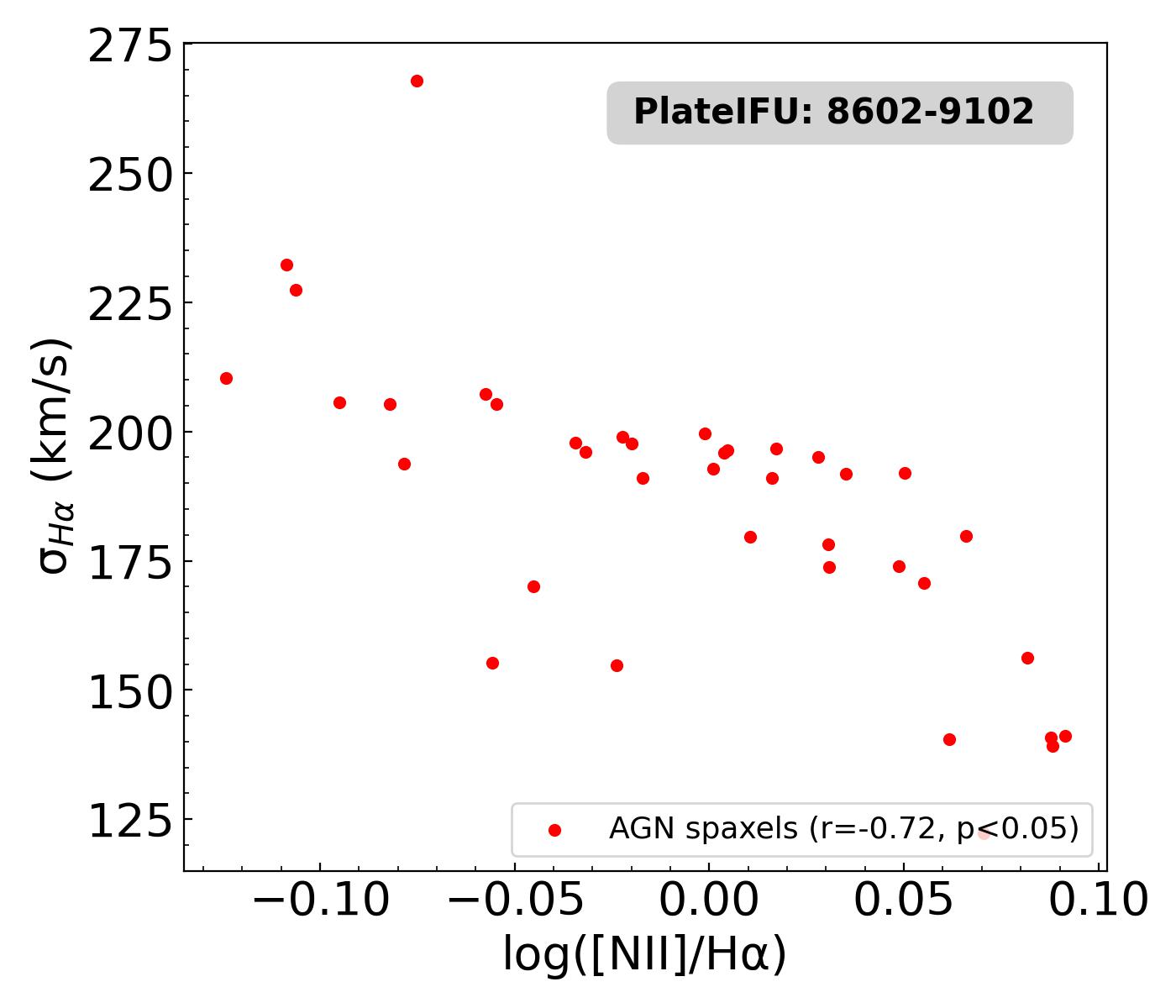}
     \end{subfigure}
     \caption{These are scatter plots showing $\sigma_{H\alpha}$ and $\log(\mathrm{[N\,\textsc{ii}]}/\mathrm{H}\alpha)$ for three representative galaxies. The Pearson correlation coefficient ($r$) for each panel is indicated in the lower right corner. In all panels, red points denote AGN spaxels located above the K01 line, while blue points indicate SF spaxels situated below it. \textit{(Left)} A galaxy exhibiting a positive correlation in SF-AGN spaxels. \textit{(Middle)} A galaxy showing a correlation within SF spaxels. \textit{(Right)} A galaxy exhibiting an anti-correlation in AGN spaxels.}
        \label{fig:shortlist}
\end{figure*}
Subsequently, we focus our analysis on the 102 MaNGA galaxies to search for and characterize candidate galactic outflows within the cluster environment. To obtain additional information on these galaxies, such as the star formation rate (SFR) and stellar masses for our sample, we used the GALEX–SDSS–WISE Legacy Catalog (GSWLC-X2; \cite{2018ApJ...859...11S}). This comprehensive catalog provides various parameters derived from spectral energy distribution (SED) fitting, utilizing data from the Galaxy Evolution Explorer (GALEX;\cite{2005ApJ...619L...1M}), the SDSS, and the Wide-field Infrared Survey Explorer (WISE;\cite{2010AJ....140.1868W}). This information for sample galaxies (described in the section \ref{sec:2}) is listed in the Table \ref{tab:sample}. The following section outlines the methodology employed to search for candidate galactic outflows and investigates their properties in detail. 

\begin{table*}[ht!]
\centering
\caption{This table presents the available parameters for all 41 sample galaxies. The columns are as follows: [1] Serial number, [2] MaNGA Plate-IFU, [3] Redshift, [4] Group number \citep{2017ApJ...842...88S}, [5] Morphology: Elliptical (E), Lenticulars (S0), Early-Type Spirals (ETS), Late-Type Spirals (LTS), and bar presence \cite{2022MNRAS.512.2222V} [6] Local environmental density log($\Sigma$) in Mpc$^{-2}$ \citep{2006MNRAS.373..469B}, [7] log(M) in $M_{\odot}$ \citep{2018ApJ...859...11S} and [8] log(sSFR) in yr$^{-1}$ \citep{2018ApJ...859...11S}.}
\label{tab:sample}
\hspace*{-2.5cm}
\resizebox{\textwidth}{!}{%
\begin{tabular}{@{}cccccccc@{}}
\toprule \toprule
\textbf{No.} &
  \textbf{PlateIFU} &
  \textbf{Redshift} &
  \textbf{Group} &
  \textbf{Morphology} &
  \makecell{\textbf{log($\Sigma$)} \\ \textbf{(Mpc$^{-2}$) }} &
  \makecell{\textbf{log($M$)} \\ \textbf{($M_{\odot}$) }} &
  \makecell{\textbf{log(sSFR)} \\ \textbf{(yr$^{-1}$)}} \\ \midrule
1  & 8312-1901   & 0.02962 & 0 & S0        & 0.65  & 9.70 & -10.74 \\
2  & 8312-6102   & 0.03255 & 0 & ETS + Bar & 0.41  & 10.60 & -10.83  \\
3  & 8312-12703  & 0.03585 & 1 & ETS      & 0.29 & 10.69 & -10.05 \\
4  & 8312-12705  & 0.03121 & 1 & ETS + Bar & 1.60  & 10.54 & -11.24 \\
5  & 8550-3701   & 0.03136 & 14 & ETS + Bar & 0.88  & 10.26 & -10.20 \\
6  & 8550-6102   & 0.02655 & 6 & LTS + Bar & 0.76  & 9.76 & -10.40 \\
7  & 8550-6103   & 0.02456 & 8 & LTS       & 0.63  & 10.49 & -10.58 \\
8  & 8550-9101   & 0.02833 & 24 & ETS      & 0.97  & 9.98 & -10.39  \\
9  & 8550-12702  & 0.03036 & 4 & ETS      & 0.90  & 11.11 & -10.99 \\
10 & 8550-12704  & 0.03311 & 0 & ETS + Bar & 0.61  & 10.98 & -11.02 \\
11 & 8602-6101   & 0.03243 & 4 & ETS       & 0.87  & 9.70 & -10.76 \\
12 & 8602-6102   & 0.03512 & 1 & ETS + Bar & 1.04  & 9.34 & -9.73  \\
13 & 8602-6103   & 0.02907 & 0 & ETS       & 0.45  & 10.36 & -10.89 \\
14 & 8602-6104   & 0.02965 & 8 & ETS + Bar & 1.17  & 10.70 & -12.05 \\
15 & 8602-9102   & 0.0322  & 10 & ETS + Bar & 0.74  & 10.62 & -11.68 \\
16 & 8602-12701  & 0.02679 & 1 & ETS + Bar & $-$   & 11.06 & -11.10 \\
17 & 8602-12702  & 0.03037 & 27 & E         & 0.34  & 10.61 & -11.60 \\
18 & 8602-12705  & 0.03185 & 1  & LTS + Bar & 0.99  & $-$ & $-$    \\
19 & 8603-6101   & 0.03118 & 1 & E         & $-$   & 11.42 & -11.42 \\
20 & 8603-9102   & 0.036   & 0 & LTS       & -0.03 & 10.53 & -10.23 \\
21 & 8604-6102   & 0.03002 & 26 & E         & 0.50  & 10.96 & -11.89 \\
22 & 8604-6104   & 0.02915 & 1 & E         & 1.76  & 10.89 & -12.63 \\
23 & 8604-9102   & 0.02904 & 0 & LTS       & 0.30  & 10.42 & -9.51  \\
24 & 8604-12702  & 0.03532 & 20 & ETS + Bar & 0.78 & 10.72 & -10.57  \\
25 & 8604-12703  & 0.03054 & 19 & ETS + Bar & 1.46 & 10.93 & -11.24 \\
26 & 8604-12704  & 0.02576 & 0  & LTS+Bar   & $-$   & $-$ & $-$    \\
27 & 8604-12705  & 0.02718 & 1 & ETS        & $-$  & 10.92 & -12.76  \\
28 & 9869-6103   & 0.03023 & 21 & ETS       & 1.22  & 10.33 & -10.46 \\
29 & 9869-9102   & 0.02785 & 21 & ETS + Bar & 1.14  & 10.71 & -10.58 \\
30 & 9869-12702  & 0.03392 & 1  & ETS       & 0.81  & 10.89 & -10.40 \\
31 & 9869-12705  & 0.02536 & 30 & ETS       & 0.82  & 9.52 & -9.86  \\
32 & 11941-6101  & 0.03405 & 0  & ETS       & 0.25  & 9.44 & -10.15 \\
33 & 11943-6102  & 0.02928 & 20 & S0       & 0.75  & 10.15 & -10.71  \\
34 & 11943-6104  & 0.03046 & 5  & ETS       & 0.68  & 10.48 & -9.90  \\
35 & 12673-3702  & 0.02794 & 0  & ETS + Bar & 0.54  & 10.26 & -10.84 \\
36 & 12673-9102  & 0.02828 & 31 & ETS + Bar & 0.99  & 10.43 & -10.59  \\
37 & 12673-12702 & 0.02847 & 1 & S0 + Bar  & 1.10 & 10.08 & -10.97 \\
38 & 12673-12705 & 0.02824 & 0  & E         & 0.35 & 10.60 & -11.69 \\
39 & 12674-6103  & 0.02979 & 2 & E        & $-$   &  $-$ & $-$    \\
40 & 12674-9102  & 0.02994 & 2 & ETS       & 0.97 & 10.52 & -11.00 \\
41 & 12674-12703 & 0.03303 & 3 & ETS + Bar & 0.99 & 11.07 & -10.48 \\ \bottomrule \bottomrule
\end{tabular}%
}
\end{table*}

\section{Outflows Detection Strategy} \label{sec:2}
The methodology described by \cite{2020AJ....159..167L} was employed to search for candidate galaxies hosting galactic outflows, specifically using the cross-correlation function (CCF) technique to construct asymmetry maps. We further investigated the ionization sources associated with the candidate galaxies using the classical Baldwin, Phillips \& Terlevich (BPT; \cite{1981PASP...93....5B}) diagnostic diagram. The velocities of these outflows were derived from analyses of the H$\alpha$ emission line. In this study, we adopted a signal-to-noise ratio (S/N) threshold of 5 for constructing emission-line maps and 10 for emission-line fitting. The spectral resolution of MaNGA corresponds to R$\sim$2000, equivalent to an instrumental velocity resolution of $\sigma_{inst} \sim$ 65 km~s$^{-1}$ (for H$\alpha$). The H$\alpha$ velocity dispersions used in this study are corrected for instrumental broadening. The detailed methodology applied in this work is described in the following sections.

\subsection{Correlations between gas kinematics and ionization}\label{sec:cor}
This study examines a sample of 102 MaNGA galaxies belonging to the galaxy cluster Abell~2199. To identify the dominant ionization source (AGN or SF) in the central regions of galaxies, we employed the BPT diagnostic diagram. To ensure reliable line-ratio measurements, we imposed an S/N threshold of 5, as described above. We adopt the \citet{2001ApJ...556..121K}(hereafter K01) line to distinguish AGN-dominated spaxels from SF spaxels, with those above the K01 line classified as AGN and those below (including both SF and composite regions) as SF spaxels.

To explore further, we analyzed the gas velocity dispersion and ionization ratios, noting that shocked or disturbed gas can exhibit enhanced velocity dispersion and ionization, and may be associated with outflowing material \citep{2010A&A...517A..28M, 2014MNRAS.444.3894H, 2017MNRAS.467.4951L}. This can be traced by elevated H$\alpha$ velocity dispersions ($\sigma_{H\alpha}$, corrected for instrumental resolution) and enhanced ionization, as traced by the $ \log(\mathrm{[N\,\textsc{ii}]}/\mathrm{H}\alpha)$ line ratio. We quantified this relationship by examining the correlation between $\sigma_{H\alpha}$ and $\log(\mathrm{[N\,\textsc{ii}]}/\mathrm{H}\alpha)$, as shown in Figure~\ref{fig:shortlist}. We emphasize that this relation is used only to identify galaxies with shocked or disturbed gas and is not, by itself, considered evidence for a galactic outflow.

We classify the results into three broad categories: Correlation (C), Anticorrelation (A), and Both (C+A). These are based on the Pearson correlation coefficient, considering only correlations with statistically significant p-values (p $<$ 0.05): positive significant correlations are classified as C, negative significant correlations as A, and galaxies showing both significant positive and negative correlations in different regions are classified as C+A.

The possible subcategories for C and A are AGN (above K01), SF (below K01), and AGN+SF (both below and above K01). For C+A, we define two cases: AGN (A) with SF (C), and AGN (C) with SF (A). Our results show that only 41 out of the 102 galaxies show a correlation/anticorrelation. These galaxies constitute the initial sample of galaxies with shocked or disturbed ionized gas for the subsequent search for candidate galactic outflows. The remaining 61 galaxies exhibit no correlation or have very low S/N. With this step, we refine our sample from the initial 102 galaxies to 41 (26: C, 13: A, 2: C+A). This step serves as an initial screening to identify galaxies with disturbed ionized gas that could be candidates for hosting galactic outflows. The refined sample of 41 galaxies is used as the starting sample for the subsequent selection and analysis. The detailed values for strong, moderate, and weak correlations are provided in the Table \ref{tab:sample_meas} for each galaxy.

\subsection{Emission lines Composite Image}
To construct the visual emission maps of the 41 galaxies, we generated composite images of the emission lines without applying any S/N threshold, using the following color scheme: Red: [N\,\textsc{ii}]$\lambda$6584\text{\AA}, Green: H$\alpha$, and Blue: [O\,\textsc{iii}]$\lambda$5007\text{\AA} (Figure \ref{fig:bpt}). This representation provides a comprehensive view of the emissions arising from different regions of each galaxy. Analysis of the emission-line maps provides information on the dominant ionization mechanisms within galaxies: [O\,\textsc{iii}]$\lambda$5007 traces AGN ionization, while the combination of H$\alpha$ and [N\,\textsc{ii}]$\lambda$6584 traces SF and shocks ionization \citep{2005ARA&A..43..769V,2010ApJ...711..818S}. When combined with the kinematic information (Sections~\ref{sec:asymm} and \ref{sec:vel}), these diagnostics help identify candidate galactic outflows.

\subsection{Nuclear Region}
The nuclear regions of galaxies are essential for identifying central ionization sources. We examined these regions using spatially resolved BPT maps generated with \texttt{sdss-marvin} \citep{2019AJ....158...74C}, requiring an S/N of at least 5. The BPT maps employ the line ratios $ \log(\mathrm{[N\,\textsc{ii}]}/\mathrm{H}\alpha) $ versus $ \log(\mathrm{[O\,\textsc{iii}]}/\mathrm{H}\beta) $, which allow a nuclear classification into the categories: SF, Composite, and AGN \citep{ 2003MNRAS.346.1055K}. In addition, we adopted the empirical demarcation of \cite{2007MNRAS.382.1415S} to distinguish between Seyferts and LINERs (Low-Ionization Nuclear Emission-line Region) in the $ \log(\mathrm{[N\,\textsc{ii}]}/\mathrm{H}\alpha) $ versus $ \log(\mathrm{[O\,\textsc{iii}]}/\mathrm{H}\beta) $ diagram. Thus, by analyzing the inner regions ($\sim$ 1-2 kpc) of each galaxy on these maps, we classified the nuclear activity as SF, Composite, LINER, or Seyfert. 

\begin{figure*}[htb!]
     \centering
     \begin{subfigure}[b]{0.32\textwidth}
     \hspace*{-1cm}
         \centering
         \includegraphics[width=1.1\textwidth]{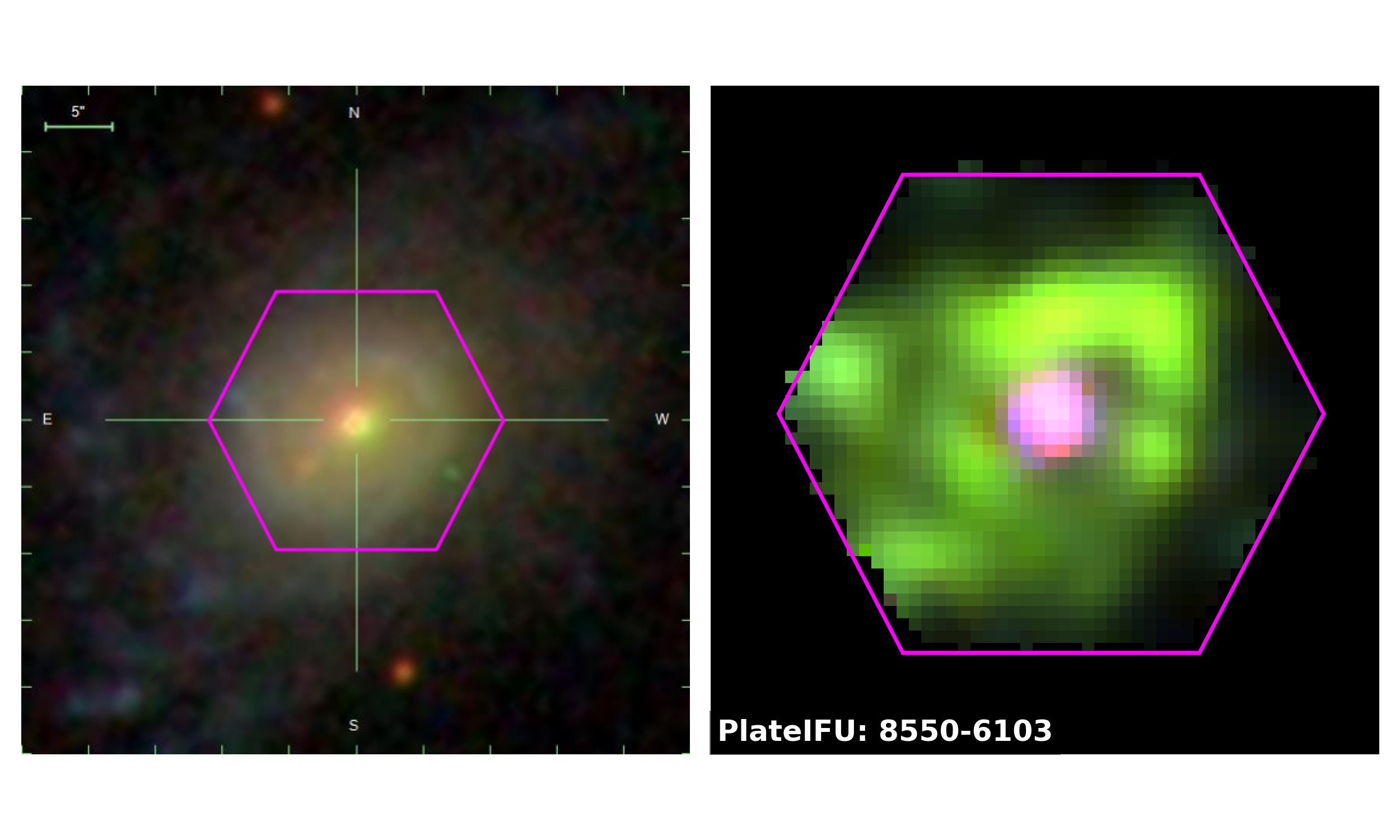}
     \end{subfigure}
     \begin{subfigure}[b]{0.55\textwidth}
         \centering
         \includegraphics[width=1.1\textwidth]{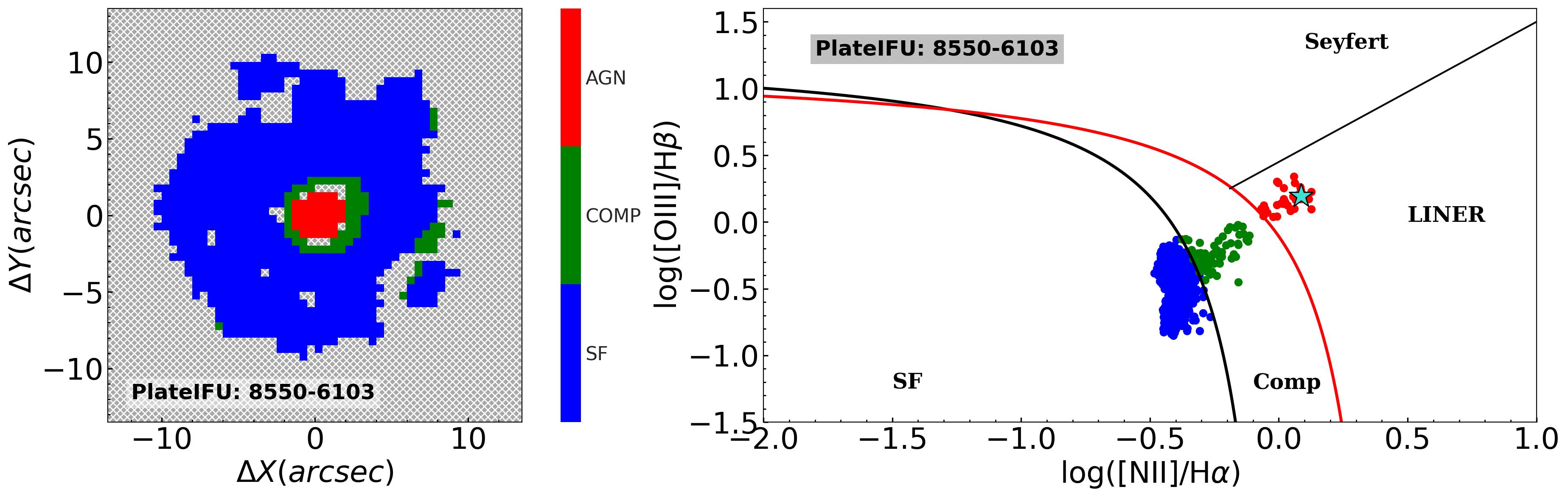}
     \end{subfigure}
     \caption{(Left) SDSS+Composite image of the galaxy (ID No. 7) constructed without applying any S/N threshold, using the following emission lines: Red: [N\,II] $\lambda$6584\text{\AA}, Green: H$\alpha$, Blue: [O\,III]$\lambda$5007\text{\AA}. \textit{(Middle)} spatially resolved BPT map and \textit{(Right)} spaxel-wise line-ratio BPT diagram used to classify AGN into Seyferts and LINERs \citep{2007MNRAS.382.1415S}. The SDSS fiber-based BPT classification of the galaxy is indicated by a star.}
    \label{fig:bpt}
\end{figure*}

To complement the spatial maps, we also used central spectral line ratios from SDSS DR17 \citep{2022ApJS..259...35A}, obtained through 3\arcsec{} fiber spectroscopy, since the inner regions of some galaxies did not reach the required S/N threshold. Although limited in spatial resolution, this nuclear spectrum provides an independent and complementary constraint on the dominant ionization mechanisms in the central regions. Figure~\ref{fig:bpt} shows the spatially resolved BPT map, the spaxel-based line-ratio diagram used to classify AGN into Seyferts and LINERs, and the SDSS fiber-based BPT classification (indicated by a star) for one example galaxy, which confirms the nuclear classification.

In the full sample of 578 galaxies, this cluster hosts 40 AGNs ($\sim$ 7\%), of which 17 ($\sim$ 3\%) are in the final MaNGA sample of 41 galaxies. We caution that LINER classifications are intrinsically ambiguous, as similar line ratios can arise from weak AGN or from retired galaxies ionized by post-AGB stars \citep{2011MNRAS.413.1687C, 2016MNRAS.461.3111B}. Consequently, our interpretation relies not only on nuclear line diagnostics but also on the spatial distribution of kinematic disturbances.

\subsection{Asymmetry} \label{sec:asymm}
In order to examine the spatial distribution of kinematically disturbed ionized gas within each galaxy, we employed the CCF technique \citep{2013MNRAS.429.2903G, 2015A&A...573A..59G, 2020AJ....159..167L}. We specifically used the H$\alpha$ emission line and the [N\,{\sc ii}]$\lambda\lambda6548, 6584$,\text{\AA} doublet, both of which are sensitive to the kinematics of ionized gas and are commonly adopted to trace outflow signatures. The MaNGA data cube was used to extract these emission lines in each spaxel, and the stellar continuum was subtracted using the corresponding MaNGA [stellar continuum] model cube to isolate the emission-line component. Prior to performing the cross-correlation, we constructed template spectra that closely matched the instrumental resolution of the observed data. Each observed spectrum in a spaxel was then cross-correlated with its corresponding template to identify the maximum correlation. To ensure reliable measurements, we imposed an S/N threshold of 10 before fitting the cross-correlated spectra, thereby minimizing noise-driven uncertainties. In the cross-correlation spectrum, the location of the central peak was shifted to the center of the velocity axis, enabling the fit of a single Gaussian profile around the peak, which provided a robust estimate of the peak velocity.

To further investigate kinematic asymmetries, we applied the line-bisector method. This technique is sensitive to deviations from Gaussian symmetry in emission-line profiles. Since outflows often produce blue- or red-wing enhancements, the bisector method allows us to quantify such features across the full spatial extent of each galaxy. We computed asymmetries at multiple intensity levels, ranging from 90\% down to 10\% of the peak flux, and subsequently derived the absolute asymmetry across these levels for each spaxel, providing a robust estimate of spectral-line skewness (refer to Figure 8 of \cite{2020AJ....159..167L} for more details).

To better characterize the strength of the asymmetry, we calculated the $W_{90}$ parameter, defined as the velocity difference between the 95th and 5th percentiles of the absolute asymmetry distribution across the intensity levels (refer to Figure 9 of \cite{2020AJ....159..167L} for more details). This yields a spatially resolved asymmetry map that highlights regions of kinematic disturbance that may be associated with galactic winds or feedback processes. For quantitative comparison, we determined the median $W_{90}$ value for regions exhibiting the strongest asymmetries, specifically the 3$\sigma$ region above the median values in the absolute asymmetry map. Within our sample, 35 out of 41 galaxies exhibit measurable asymmetries above this statistical threshold, as summarized in Table~\ref{tab:sample_meas}. We note that the dynamically active environment of Abell 2199 may also contribute to asymmetric line profiles. Therefore, the galaxies identified in this step are regarded as candidate galaxies that may host galactic outflows and are examined further in the following section.

Furthermore, the measured asymmetric regions are used to estimate the associated velocities across each galaxy.

\subsection{Velocity} \label{sec:vel}
We measured the velocity width in regions exhibiting the strongest asymmetries by constructing a $W_{80}$ map. The $W_{80}$ parameter corresponds to the velocity width that encloses 80\% of the total H$\alpha$ line flux and is commonly used to characterize the kinematics of ionized gas, particularly when the emission-line profiles are non-Gaussian. We calculated $W_{80}$ for the H$\alpha$ emission line, since galactic outflows can be driven by both AGN and stellar feedback.

To compute this, we first calculate the cumulative flux as a function of velocity:

\begin{equation}
\Phi(v) = \int_{-\infty}^{v} F_v(v') \, dv',
\end{equation}

where \( F_v(v') \) is the flux at velocity \( v' \). We used this to identify the velocities \( v_{90} \) and \( v_{10} \), which correspond to the velocities at which the cumulative flux reaches 90\% and 10\% of the total flux, respectively. The velocity width is then defined as $W_{80} = v_{90} - v_{10}$. After generating the $W_{80}$ map, we extract the values corresponding to the strong asymmetric regions. 

To obtain accurate $W_{80}$ measurements, we performed spectral fitting of the H$\alpha$ emission lines using both single- and double-Gaussian (narrow + broad) models. For each spaxel, the best-fit model was selected based on the reduced $\chi^2$ value, following the method of \cite{2020MNRAS.492.4680W,2025arXiv250307779R}. When the reduced $\chi^2$ favored the double-Gaussian model, we adopted that fit to determine the broad component of the H$\alpha$ emission line for measuring the velocity. For the identified $3\sigma$ asymmetry regions, we characterize the outflow velocity following the non-parametric definition given by \citet{2019ApJ...884...54M}. To account for both blueshifted and redshifted components of the outflow, we defined the outflow velocity as $v_{\text{out}} = |v_0| + W_{80}/2$. Here, $v_0$ is the velocity offset between the narrow and broad components, where $v_0$ is negative for the blueshifted and positive for the redshifted gas. The $W_{80}$ values are derived from the broad component of H$\alpha$ emission line for the strong asymmetry regions and used for velocity estimation. A broad H$\alpha$ component is identified in 22 out of 35 galaxies, as listed in Table~\ref{tab:sample_meas}.

Broad emission-line components are widely recognized as tracers of galactic winds and feedback processes (e.g. \citealt{2015MNRAS.446.2186M, 2019ApJ...873..102F, 2019MNRAS.486..344R, 2020MNRAS.492.4680W, 2021A&A...654A.128C, 2023MNRAS.524.5827F, 2024MNRAS.531.4017O}). Therefore, the detection of a broad H$\alpha$ component, together with the asymmetry analysis, provides stronger evidence for candidate galactic outflows. Consequently, these 22 galaxies are considered our candidate galactic outflow sample. However, given the spatial resolution of MaNGA, we cannot unambiguously determine the detailed geometry of the outflows. Thus, the 22 galaxies represent the most stringent candidate-outflow selection based on the available MaNGA data, rather than a sample of unambiguously confirmed outflows.

In this context, $W_{90}$ and $W_{80}$  represent different diagnostics of the emission-line shape, with $W_{90}$ (km s$^{-1}$) capturing line-profile asymmetries from the peak flux, ranging from 7.69$-$72.55 km s$^{-1}$, and $W_{80}$ (km s$^{-1}$) reflecting the velocity width, ranging from 280.91$-$747.53 km s$^{-1}$.

\subsection{Outflow Properties}
We estimated the physical properties of the ionized outflows using the relations provided by \citet{2019PASJ...71...29C}. Specifically, we derived the ionized gas mass, outflow radius, mass outflow rate, momentum, and kinetic power from the emission-line data.\\

Ionized Gas Mass: The mass of ionized gas ($M_{\text{ion}}$) can be estimated using the observed luminosity of the H$\alpha$ emission line. The formulas are given by:

\begin{equation*}
M_{\text{ion}} = 3.33 \times 10^8 \left( \frac{L_{\text{H}\alpha}}{10^{43} \, \mathrm{erg\,s}^{-1}} \right) \left( \frac{100\, \mathrm{cm}^{-3}}{n_e} \right) M_\odot,
\end{equation*}

Where $n_e$ is the electron density, and it is estimated for each spaxel of the galaxy using the best-fit parameters given by \cite{2016ApJ...816...23S} for emission line ratios [S\,\textsc{ii}]$\lambda6716/\lambda6731$.\\

Radius: The radius of the outflow region, $R$, is derived as the mean radial distance of the highest-asymmetry regions from the galaxy nucleus. This provides a characteristic scale tracing the spatial extent of the ionized gas. To quantify the extent of these asymmetries relative to the host galaxy structure, we use the r$_{50}$ and r$_{90}$ radii from the NASA–Sloan Atlas (NSA) catalog, version $V\_1\_0\_1$ \citep{2011AJ....142...31B}. We classify the extent of asymmetries as central (radius $<$ r$_{50}$), disk-scale (r$_{50}$ $\leq$ radius $\leq$ r$_{90}$), and extended (radius $>$ r$_{90}$), as listed in Table~\ref{tab:sample_meas}.\\

Mass Outflow Rate: The mass outflow rate is given as $\dot{M}_{\text{out}} = \frac{M_{\text{ion}} \cdot v_{\text{out}}}{R_{\text{out}}} \times 3$, where $R_{\text{out}}$ is the characteristic radius of the outflow region \citep{2019PASJ...71...29C}. No inclination correction is applied because the inclination of the outflow cannot be determined from the available MaNGA data, and the outflow axis is not necessarily aligned with the host galaxy disk.\\

Outflow Momentum: The outflow momentum of the ionized gas outflow is computed as $P_{\text{out}} = {M}_{\text{out}} \cdot v_{\text{out}}$ \citep{2019PASJ...71...29C}. This parameter quantifies the mechanical momentum carried by the outflow.\\

Energy Ejection Rate: The kinetic energy injection rate, or kinetic power, is calculated as $\dot{E}_{\text{kin}} = \frac{1}{2} \dot{M}_{\text{out}} \cdot v_{\text{out}}^2$ \citep{2019PASJ...71...29C}.\\

For the subsequent quantitative estimation of outflow properties, additional constraints from the [S\,\textsc{ii}] lines are required to determine the electron density. Reliable measurements could be obtained for 11 of these 22 candidate galaxies, thereby forming the most robust subsample for the quantitative outflow analysis (discussed in Section~\ref{sec:other}).

\subsection{Maps}
We extend our analysis to additional diagnostic maps to investigate the physical properties of the ionized gas. These include the kinematic misalignment between the gas and stellar velocities, as well as equivalent width (EW) maps of H$\alpha$, [N\,\textsc{ii}], and [O\,\textsc{iii}]. These maps provide complementary information on the ionized gas properties and are used, together with the kinematic diagnostics, to identify candidate galactic outflows. The EW of H$\alpha$ serves as a tracer of SF activity and the strength of the ionized gas, whereas the [N\,\textsc{ii}] and [O\,\textsc{iii}] EW maps complement the emission-line ratio diagnostics in probing the ionization state and possible contributions from shocks or AGN activity. \citep{2011MNRAS.413.1687C}. By comparing these maps with the asymmetry maps, we are able to more effectively characterize the spatial extent and kinematic properties of the candidate outflows.

In addition, galactic outflows can contribute to kinematic misalignments between the gaseous and stellar velocity fields, although such misalignments may also arise from environmental processes and galaxy interactions. In dynamically undisturbed systems, the ionized gas and stars typically exhibit similar rotational patterns, whereas feedback-driven outflows may induce significant departures from this alignment. Detecting such misalignments provides a means to investigate the possible influence of outflows on global galaxy dynamics and to identify potential signatures of feedback processes. The kinematic position angles were measured using the \textsc{pafit} v2.0.8 Python package \citep{2006MNRAS.366..787K}. Galaxies with a position angle difference greater than 10$^\circ$ between the stellar and H$\alpha$ velocity fields are considered kinematically decoupled. We have measured the kinematic misalignments for the whole sample of galaxies, as listed in the Table \ref{tab:sample_meas}.

We acknowledge that misalignments between gas and stellar kinematics may also result from environmental effects, such as tidal interactions or ram-pressure stripping, which are common in galaxy clusters, particularly near their cluster centers \citep{2006PASP..118..517B, 2017ApJ...844...48P, 2026ApJ..1004...73B}. In our sample, while visual inspection confirms that some galaxies exhibit tidal interaction signatures, they do not show the characteristic morphology of ram-pressure stripping. Nevertheless, similar kinematic misalignments have been reported in outflow-hosting galaxies in the field \citep{2020AJ....159..167L, 2020MNRAS.492.4680W}, indicating that such signatures are not exclusive to environmentally driven mechanisms. 

In our sample, while misalignments and outflows often coexist, we observe significant asymmetries in several galaxies where the gas and stellar kinematics remain globally aligned. This indicates that global misalignment is not necessarily a prerequisite for an outflow activity; internal feedback (AGN or SF) may disturb local gas kinematics, producing the observed $W_{80}$ and $W_{90}$ signatures, without altering the galaxy's overall rotation axis.

In the following sections, we apply this methodology to the selected galaxies and systematically analyze their spatially resolved properties to investigate the nature and properties of candidate outflows in Abell\,2199.

\begin{table*}[ht!]
\centering
\caption{This table presents the measured parameters for all 41 sample galaxies. The columns are as follows: [1] Serial number [2] Nuclear region identified using the BPT diagram, [3] Correlation between H$\alpha$ velocity dispersion and [N\textsc{ii}]/H$\alpha$, [4] Correlation type, [5] Correlation strength: strong (S; correlation coefficient ($r$) $> 0.5$), moderate (M; $r$=0.2–0.5), and weak (W; $r< 0.2$) [6] Median value of $W_{90}$ in high-asymmetry regions ($km\,s^{-1}$), [7] Median value of $V_{out}$ in high-asymmetry regions ($km\,s^{-1}$) for broad component of H$\alpha$, [8] Radial extent of asymmetry, classified using the mean radius of high-asymmetry spaxels from the centre of the galaxy: central (radius $<$ r$_{50}$), disk-scale (r$_{50}$ $\leq$ radius $\leq$ r$_{90}$), and extended (radius $>$ r$_{90}$), [9] Kinematic position angle difference (in degrees) between stellar and gas velocity. }
\label{tab:sample_meas}
\hspace*{-2.2cm}
\resizebox{1.1\textwidth}{!}{%
\begin{tabular}{@{}ccccccccc@{}}
\toprule \toprule
\textbf{No.} &
  \textbf{Nuclei Region} &
  \textbf{Correlation} &
  \textbf{Correlation Type} &
  \makecell{\textbf{Correlation} \\ \textbf{strength}} &
  \makecell{\textbf{$W_{90}$} \\ \textbf{($km\,s^{-1}$)}} &
  \makecell{\textbf{$v_{out}$} \\ \textbf{($km\,s^{-1}$)}} &
  \makecell{\textbf{Asymmetry} \\ \textbf{extent}} &
  \textbf{$|\Delta \text{{PA}}|_{\text{{stars-gas}}}$ ($^\circ$)}
  \\ \midrule
1  & Composite & A  & SF             &  S & $-$  & $-$  & $-$ & 105.50 $\pm$ 6.79\\
2  & Composite & A* & AGN(A) + SF(C) &  M & 33.98 $\pm$ 2.70 & $-$  & disk-scale & 2.50 $\pm$ 3.05 \\
3  & SF        & C  & SF             &  S & 10.94 $\pm$ 0.99 & 598.36 $\pm$ 29.68 & disk-scale & 1.50 $\pm$ 2.70 \\
4  & LINER     & A  & AGN            &  M & 25.14 $\pm$ 3.91 & 673.16 $\pm$ 71.58 & disk-scale & 24.00 $\pm$ 7.52 \\
5  & Composite & C  & SF             &  W & 41.23 $\pm$ 2.82 & $-$  & disk-scale & 47.00 $\pm$ 2.30 \\
6  & SF        & C  & SF             &  S & 18.39 $\pm$ 2.59 & 285.65 $\pm$ 7.50 & central & 2.50 $\pm$ 5.26  \\
7  & LINER     & C  & AGN-SF         &  S & 7.93 $\pm$ 0.19 & 367.36 $\pm$ 33.21 & central & 0.00 $\pm$ 3.61 \\
8  & SF        & C  & SF             &  S & 37.56 $\pm$ 3.36 & $-$  & central & 82.50 $\pm$ 2.80  \\
9  & LINER     & C  & AGN-SF         &  S & 35.75 $\pm$ 1.85 & 215.79 $\pm$ 14.61 & disk-scale & 11.50 $\pm$ 0.71 \\
10 & LINER     & A* & SF(A) + AGN(C) &  W & 7.72 $\pm$ 0.36 & 458.42 $\pm$ 47.20 & central & 71.00 $\pm$ 5.02 \\
11 & Composite & C  & SF             &  S & 17.94 $\pm$ 2.14 & $-$  & disk-scale & 45.00 $\pm$ 3.04\\
12 & SF        & C  & SF             &  S & 11.74 $\pm$ 4.21 & $-$ & disk-scale & 54.00 $\pm$ 4.28 \\
13 & SF        & C  & SF             &  S & 10.94 $\pm$ 1.44 & 625.32 $\pm$ 43.13  & central & 170.50 $\pm$ 3.54\\
14 & Composite & A  & SF             &  M & $-$ & $-$  & $-$ & 77.00 $\pm$ 2.06 \\
15 & LINER     & A  & AGN            &  S & $-$  & $-$  & $-$ & 113.00 $\pm$ 1.12\\
16 & LINER     & C  & AGN-SF         &  S & 30.14 $\pm$ 1.52 & $-$  & central & 0.50 $\pm$ 3.16\\
17 & SF        & C  & SF             &  S & 31.49 $\pm$ 2.20 & 534.81 $\pm$ 81.68 & central & 6.00 $\pm$ 31.00 \\
18 & LINER     & A  & AGN            &  M & 17.06 $\pm$ 0.91 & 481.68 $\pm$ 114.43   & central & 126.50 $\pm$ 1.82  \\
19 & LINER     & A  & AGN            &  M & 45.01 $\pm$ 3.48 & $-$ & central & 2.00 $\pm$ 0.71 \\
20 & Composite & C  & SF             &  M & 7.69$\pm$ 0.69 & 441.09 $\pm$ 22.17 & disk-scale & 1.00 $\pm$ 3.01 \\
21 & LINER     & C  & AGN            &  W & 49.98 $\pm$ 7.13 & $-$  & central & 161.50 $\pm$ 17.77\\
22 & LINER     & A  & AGN            &  S & $-$  & $-$  & $-$ & 71.50 $\pm$ 7.77\\
23 & SF        & C  & SF             &  S & 14.17 $\pm$ 0.51 & 249.40 $\pm$ 6.91 & disk-scale & 22.00 $\pm$ 4.78 \\
24 & SF        & C  & SF             &  S & 18.92 $\pm$ 0.62 & 460.81 $\pm$ 22.66  & central & 0.00 $\pm$ 1.80 \\
25 & LINER     & C  & SF             &  W & 28.77 $\pm$ 2.37 & 533.93 $\pm$ 17.02  & central & 8.00 $\pm$ 1.58\\
26 & SF        & A  & SF             &  W & 9.35 $\pm$ 0.82 & 299.67 $\pm$ 38.56   & disk-scale & 2.00 $\pm$ 5.13\\
27 & LINER     & A  & AGN            &  M & $-$ & $-$  & $-$ & 8.00 $\pm$ 5.27\\
28 & SF        & C  & SF             &  W & 15.59 $\pm$ 2.22 & 445.44 $\pm$ 105.17  & disk-scale & 7.00 $\pm$ 8.78\\
29 & Composite & C  & SF             &  M & 23.70 $\pm$ 3.00 & 346.88 $\pm$ 100.85 & disk-scale & 26.50 $\pm$ 12.99\\
30 & Composite & C  & SF             &  S & 32.90 $\pm$ 1.44 & 204.32 $\pm$ 66.69  & disk-scale & 52.00 $\pm$ 1.35\\
31 & SF        & C  & SF             &  M & 35.09 $\pm$ 2.73 & 398.74 $\pm$ 17.80  & disk-scale & 19.00 $\pm$ 1.58\\
32 & SF        & A  & SF             &  M & 19.32 $\pm$ 4.12 & $-$  & central & 8.50 $\pm$ 4.50\\
33 & Composite & C  & SF             &  S & 33.35 $\pm$ 1.74 & 557.16 $\pm$ 15.90   & disk-scale & 160.00 $\pm$ 2.80\\
34 & Seyfert   & C  & AGN            &  M & 30.87 $\pm$ 3.06 & 528.94 $\pm$ 31.37  & disk-scale & 48.00 $\pm$ 8.43 \\
35 & Composite & C  & SF             &  S & 22.36 $\pm$ 1.13 & 434.56 $\pm$ 39.95 & disk-scale & 2.50 $\pm$ 3.05 \\
36 & Composite & C  & SF             &  S & 16.56 $\pm$ 1.58 & $-$  & disk-scale & 16.00 $\pm$ 6.27 \\
37 & LINER     & C  & AGN-SF         &  S & 60.68 $\pm$ 11.55 & $-$  & disk-scale & 46.50 $\pm$ 4.78\\
38 & LINER     & C  & AGN            &  S & 72.55 $\pm$ 41.02 &  $-$  & disk-scale & 60.50 $\pm$ 0.71  \\
39 & LINER     & A  & AGN            &  M & $-$  & $-$ & $-$ & 63.50 $\pm$ 1.35\\
40 & SF        & A  & SF             &  M & 39.81 $\pm$ 7.48 & 601.55 $\pm$ 83.48 & disk-scale & 4.00 $\pm$ 0.90\\
41 & Seyfert   & C  & AGN-SF         &  S & 11.77 $\pm$ 0.42 & $-$ & central & 0.00 $\pm$ 1.12\\ \bottomrule \bottomrule
\end{tabular}%
}
{\footnotesize *These two galaxies fall into the C+A category (see Section~ \ref{sec:cor} for details).}
\end{table*}

\section{Analysis and Results}
For galaxies selected using the log([N\,\textsc{ii}]/H$\alpha$)–$\sigma_{H\alpha}$ diagnostic, we constructed asymmetry maps by quantifying deviations of the line profiles from Gaussian symmetry. This was achieved with a bisector method applied to the correlated spectra of the H$\alpha$ and [N\,\textsc{ii}] emission lines (described in Section \ref{sec:asymm}). Importantly, the asymmetries are not restricted to the regions containing the originally BPT-classified spaxels but can extend across the galaxy. While such asymmetries may arise from a variety of processes, including gravitational or hydrodynamic interactions in the dynamically active environment of Abell~2199, they can also trace disturbed gas associated with feedback. Therefore, the asymmetry analysis is used as an additional screening step rather than as a definitive indicator of galactic outflows.

The subsequent broad-component analysis provides a more robust diagnostic of outflowing gas. Consequently, the analyses presented in this section are based on progressively refined samples, with each selection step providing an additional constraint on candidate outflow activity. Starting from a parent sample of 578 spectroscopically confirmed members of Abell~2199, 102 galaxies with available MaNGA observations are selected for analysis. Applying the ionization--velocity dispersion diagnostic reduced the sample to 41 galaxies showing signatures of shocked or disturbed ionized gas. The asymmetry analysis further refined the sample to 35 galaxies. Finally, the detection of a broad H$\alpha$ emission component, a widely used tracer of galactic winds, identified 22 galaxies as candidate galactic outflows. Thus, the samples of 41 and 35 galaxies represent successive selection stages, while the 22 galaxies constitute the stringent candidate outflow sample. Different analyses in the following sections use the appropriate subsample depending on the measurement being investigated.

We compiled essential information for a selected sample of galaxies using the methodology outlined in the previous section. The dataset includes properties such as the nuclear region, correlation type, morphology, the $W_{90}$ and $v_{out}$ parameters, local environmental density \citep{2006MNRAS.373..469B}, and the specific star formation rate (sSFR, defined as the star formation rate per unit stellar mass), as summarized in Table~\ref{tab:sample} and \ref{tab:sample_meas}. Galaxies are classified into three local environmental density regimes based on the local density parameter ($\Sigma$): low density ($\log \Sigma,(\mathrm{Mpc^{-2}}) \leq -0.5$), intermediate density ($-0.5 < \log \Sigma,(\mathrm{Mpc^{-2}}) < 0.5$), and high density ($\log \Sigma,(\mathrm{Mpc^{-2}}) \geq 0.5$), following \citet{2006MNRAS.373..469B}. Similarly, galaxies are classified according to their sSFR, adopting the scheme of \citet{2014SerAJ.189....1S}: star-forming ($\log(\mathrm{sSFR}) \geq -10.8$), green valley ($-11.8 < \log(\mathrm{sSFR}) < -10.8$), and quenched ($\log(\mathrm{sSFR}) \leq -11.8$).

With these measurements in place, we proceed to investigate the properties of candidate galactic outflows. In particular, we examine the outflow mass rate and momentum, and we explore their variation with cluster-centric distance. We also verify that there is no strong dependence of cluster-centric distance on stellar mass within our sample.

\begin{figure*}[htb!]
     \centering
     \begin{subfigure}[b]{0.49\textwidth}
         \centering
         \includegraphics[width=\textwidth]{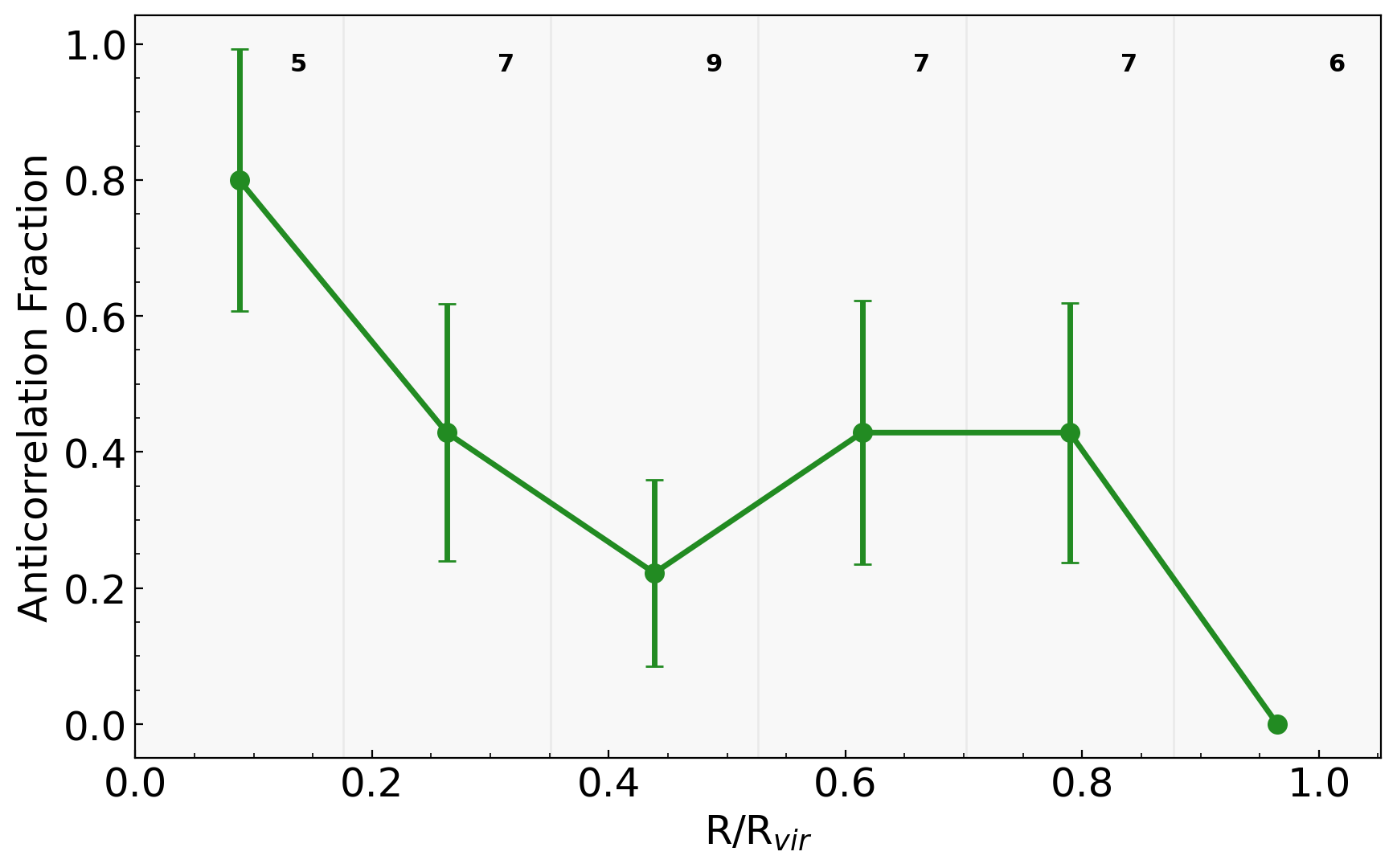}
     \end{subfigure}
     \begin{subfigure}[b]{0.49\textwidth}
         \centering
         \includegraphics[width=\textwidth]{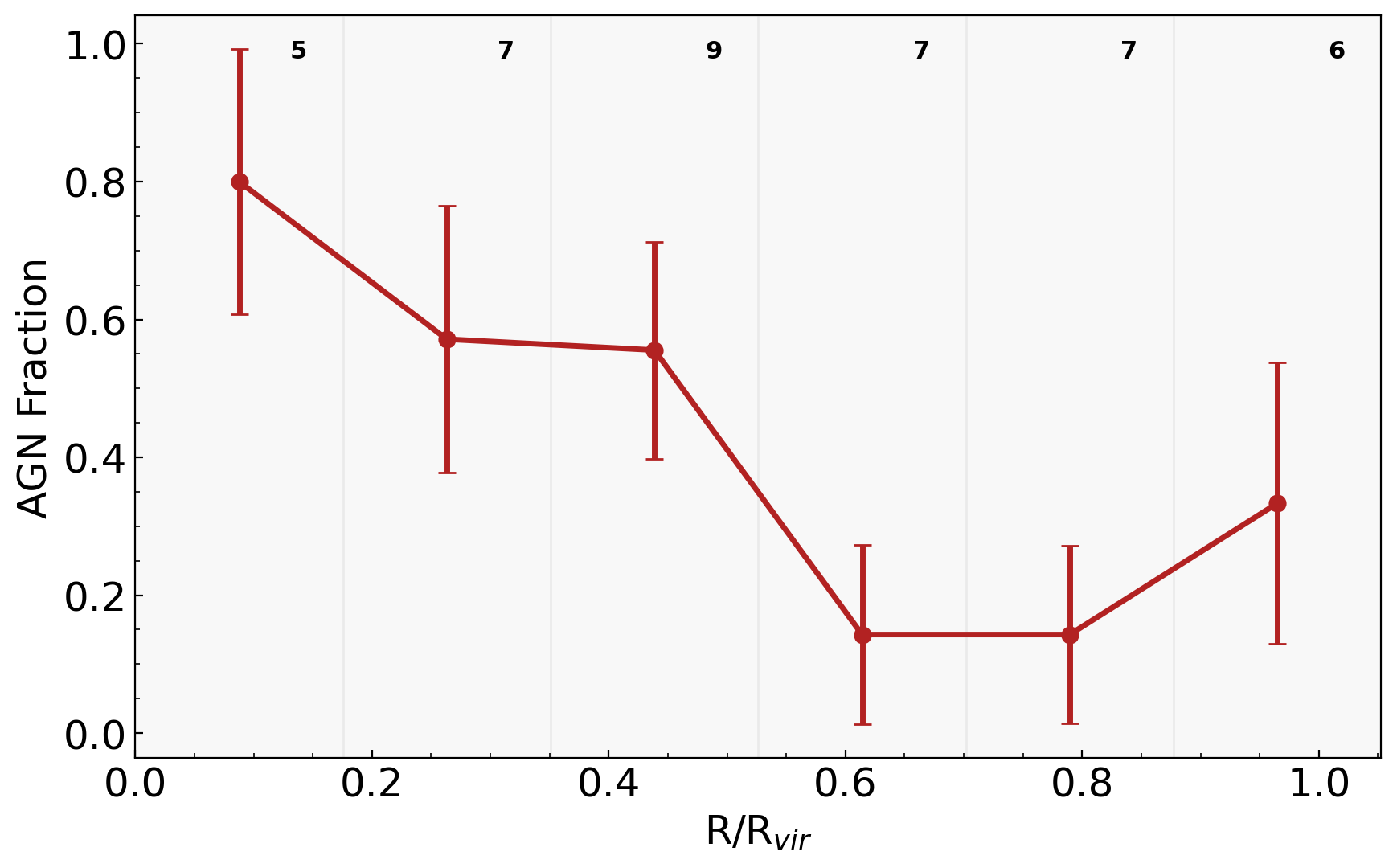}
     \end{subfigure}\\[1ex]
     \begin{subfigure}[b]{0.495\textwidth}
         \centering
         \includegraphics[width=\textwidth]{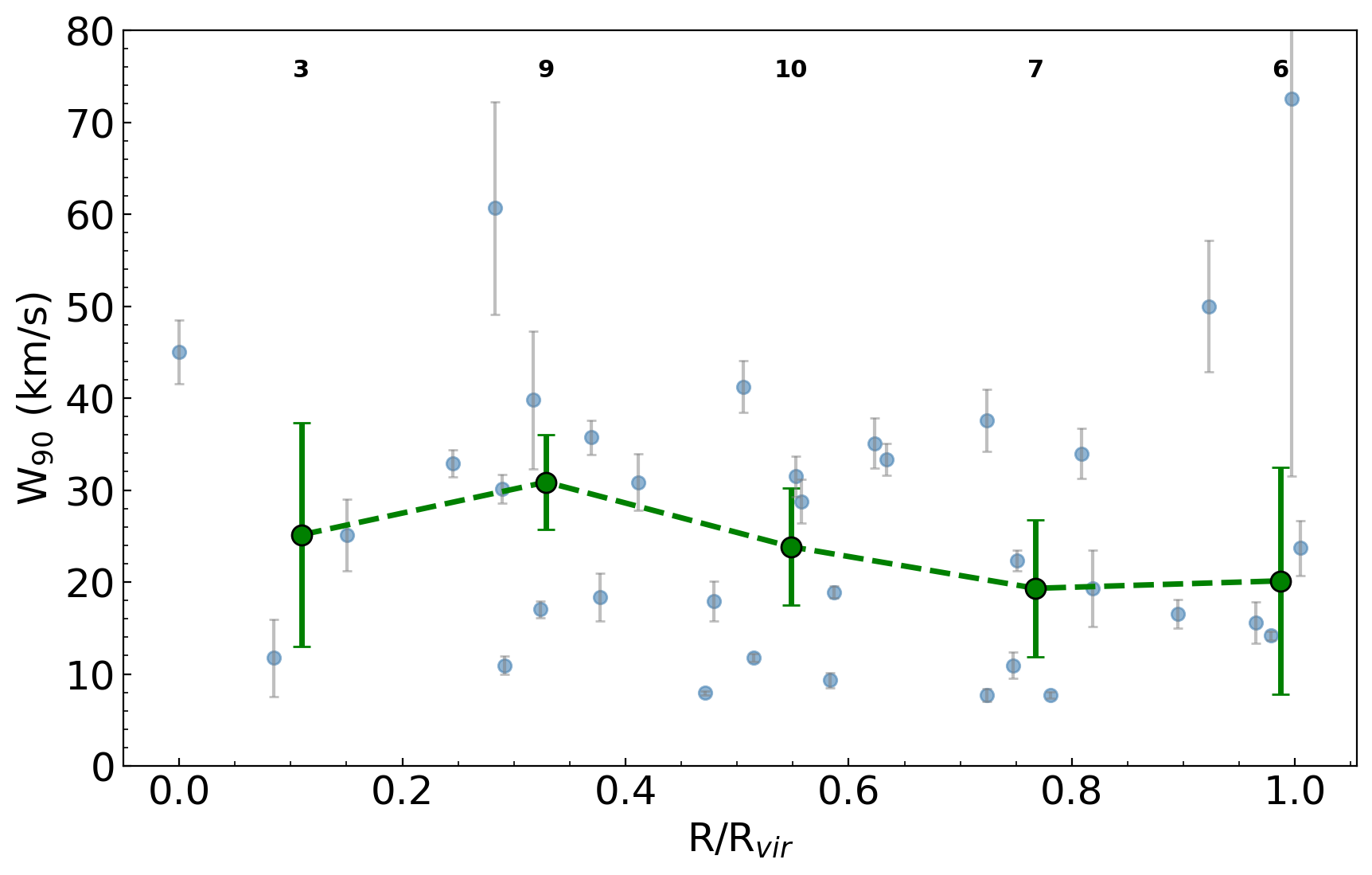}
     \end{subfigure}
     \begin{subfigure}[b]{0.49\textwidth}
         \centering
         \includegraphics[width=\textwidth]{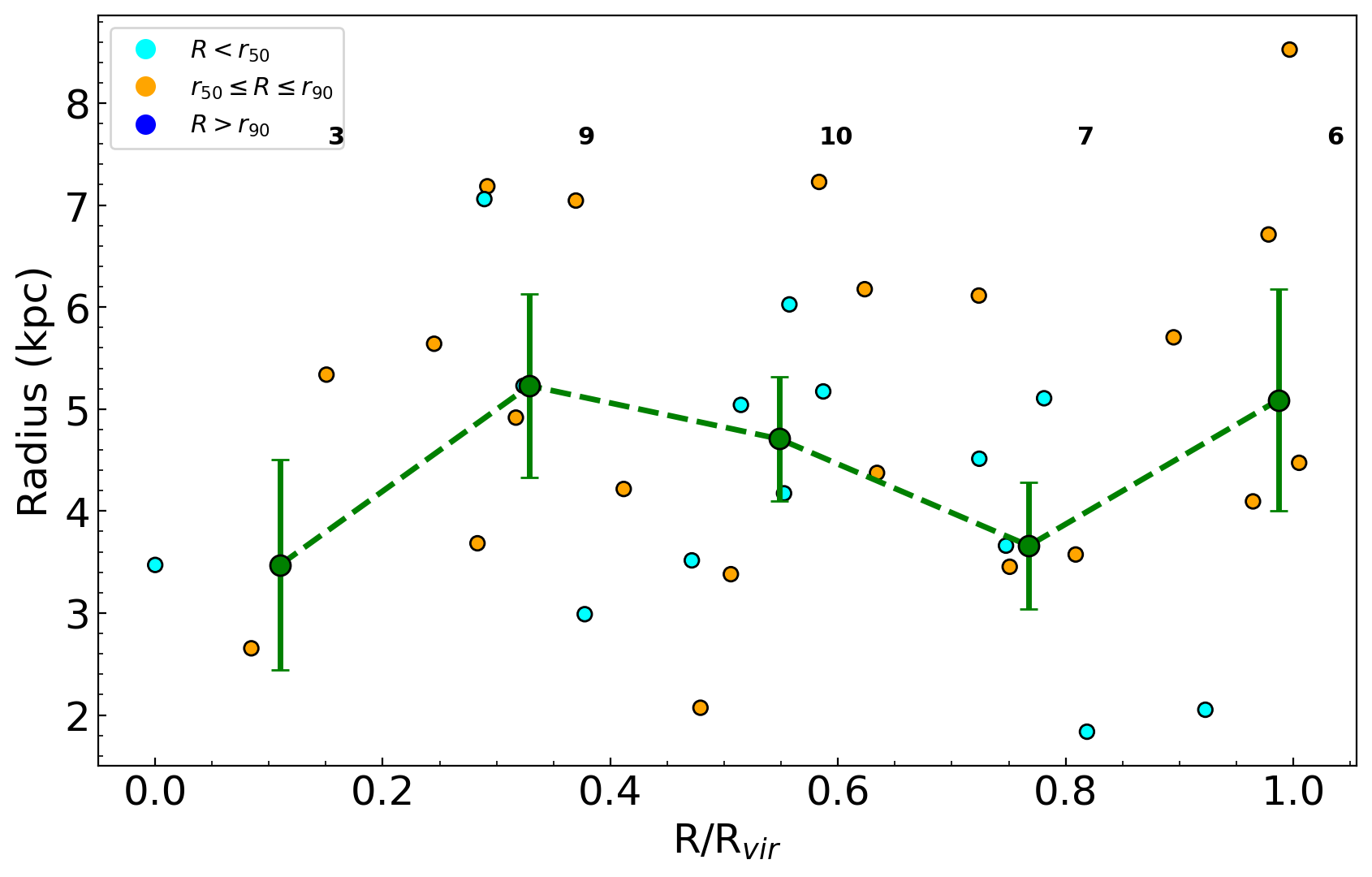}
     \end{subfigure}
     \caption{\textit{(Top left; 41 galaxies)} Distribution of anti-correlation galaxies with projected cluster-centric distance. \textit{(Top right; 41 galaxies)} Distribution of galaxies hosting AGNs.  \textit{(Bottom left; 35 galaxies)} $W_{90}$ and \textit{(Bottom right; 35 galaxies)} radius as a function of cluster-centric distance. Radius is further classified into three categories: inside r$_{50}$ (cyan), between r$_{50}$ and r$_{90}$ (orange), and beyond r$_{90}$ (blue). There are no galaxies with asymmetries that extend beyond R$_{90}$. The bin size is 0.4 Mpc in the top panel, and 0.5 Mpc in the bottom panel. The numbers shown above the plot indicate the number of galaxies in each bin, and the error bars are estimated using bootstrap sampling.}
        \label{fig:clustercenter}
\end{figure*}

\begin{figure}[htb!]
    \centering
    \includegraphics[width=1\linewidth]{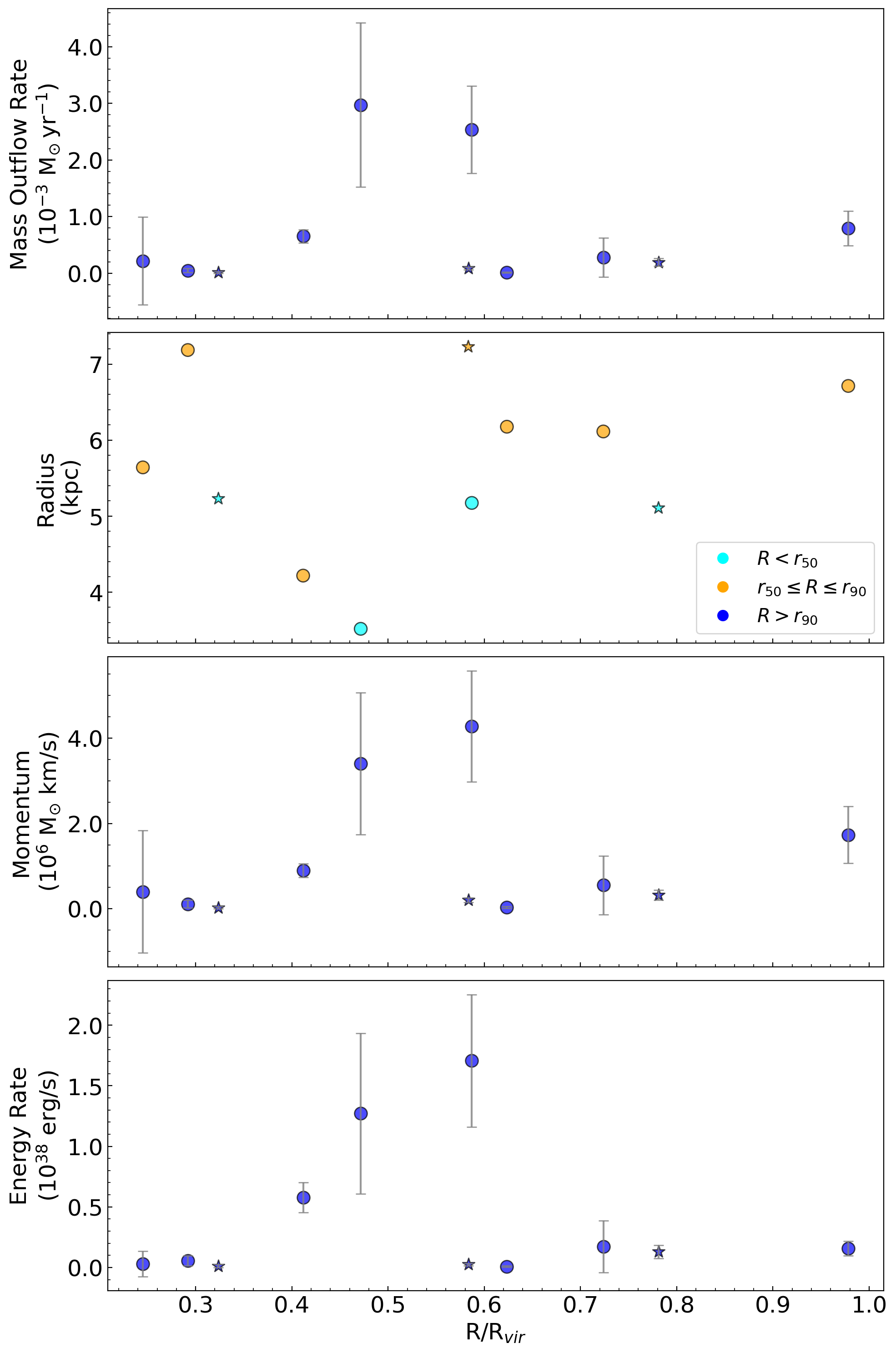}
    \caption{Outflow properties of the 11 candidate galaxies with reliable quantitative outflow measurements as a function of cluster-centric distance. From top to bottom, the panels show: (1) the mass outflow rate, (2) the radius, color-coded by its location relative to each galaxy’s r$_{50}$ and r$_{90}$ radii, (3) the outflow momentum, and (4) the outflow energy rate. Here, star markers represent anticorrelation galaxies, while circle markers represent correlation galaxies.}
    \label{fig:clustercenter1}
\end{figure}

\subsection{Cluster-centric variations}
To investigate the properties of candidate galactic outflows as a function of cluster-centric distance, we analyzed their distribution with respect to the cluster center. In particular, we examined how different spectral and kinematic diagnostics—such as emission-line correlations, nuclear activity classifications, velocity asymmetries, and other outflow characteristics—vary with projected cluster-centric distance. To facilitate comparison with other studies, all projected cluster-centric distances are normalized by the cluster virial radius throughout this work. Although our sample comprises a small number of galaxies, which is insufficient for drawing firm statistical conclusions, we nevertheless identify several noteworthy trends that are discussed in the following sections.

\subsubsection{Correlation and Anticorrelation}
To investigate their spatial distribution within the cluster, we analyzed galaxies exhibiting correlation and anticorrelation trends in the log([N\,\textsc{ii}]/H$\alpha$) versus $\sigma_{H\alpha}$ diagrams as a function of cluster-centric distance (Figure~\ref{fig:clustercenter}). We find that galaxies showing anticorrelation are more concentrated toward the cluster center, whereas those exhibiting correlation tend to dominate at larger distances from the center.

This spatial segregation suggests that the anticorrelated galaxies, which are predominantly classified as LINERs, are more concentrated toward the central regions. These galaxies may experience enhanced ionization without necessarily producing strong mass outflows, consistent with the relatively low momentum measured for this population (see further discussion in Section~\ref{sec:discussion}).

\subsubsection{AGN vs SF}
We also investigated the nuclear spectral classifications of the galaxies. We find that SF and composite nuclei exhibit similar trends as a function of cluster-centric distance; therefore, we combined them to improve the statistical significance.

Our analysis shows that galaxies hosting AGNs are preferentially located near the cluster center, as illustrated in Figure~\ref{fig:clustercenter}, with their fraction steadily decreasing with increasing distance. Although the outermost radial bin shows a slight increase in the AGN fraction, this trend lies within the uncertainties and should therefore be treated with caution.

\subsubsection{Asymmetries}
We also analyzed asymmetries using the $W_{90}$ parameter as a diagnostic. The individual $W_{90}$ values show considerable scatter across different cluster-centric distances, without a clear radial trend. The binned mean values exhibit a weak, non-monotonic variation with cluster-centric distance, although this should be interpreted with caution given the limited sample size. These asymmetries may arise from several processes, including feedback associated with galactic outflows and environmental interactions such as tidal interactions.

\subsubsection{Other Properties} \label{sec:other}
We analyzed additional outflow properties, including the mass outflow rate, outflow radius, momentum, and energy ejection rate, as a function of cluster-centric distance. However, in several galaxies exhibiting the strongest asymmetries, measurements of the broad component of the [S\,\textsc{ii}] line ratio are unavailable. These measurements are essential for estimating the electron density. In their absence, the mass outflow rate and its derivative properties cannot be reliably computed, resulting in a reduced galaxy sample of eleven (ID no.: 3, 7, 10, 18, 20, 23, 24, 26, 30, 31, 34) for these parameters.

Interestingly, we find that the mass outflow rate, momentum, and energy ejection rate peak at intermediate distances from the cluster center (Figure~\ref{fig:clustercenter1}). However, this apparent enhancement is driven mainly by two galaxies, whose deviations from the remaining sample are $\sim1.7–2.8\sigma$. Therefore, given the limited sample size and the uncertainties in these measurements, we cannot establish a statistically significant radial trend. This region also corresponds to a transition zone between SF and quenched galaxies \citep{2026arXiv260528758W}, possibly consistent with enhanced feedback activity during this phase. In contrast, the characteristic outflow radius shows a similar radial trend, with more extended asymmetries in galaxies located near the cluster center, which then decrease toward intermediate regions, showing that the extent of the asymmetries varies with cluster-centric distance. This trend is not observed in the full sample of galaxies, as shown in the bottom-right panel of Figure \ref{fig:clustercenter}.

\begin{figure*}
    \centering
    \begin{subfigure}[b]{0.49\textwidth}
         \centering
         \includegraphics[width=\textwidth]{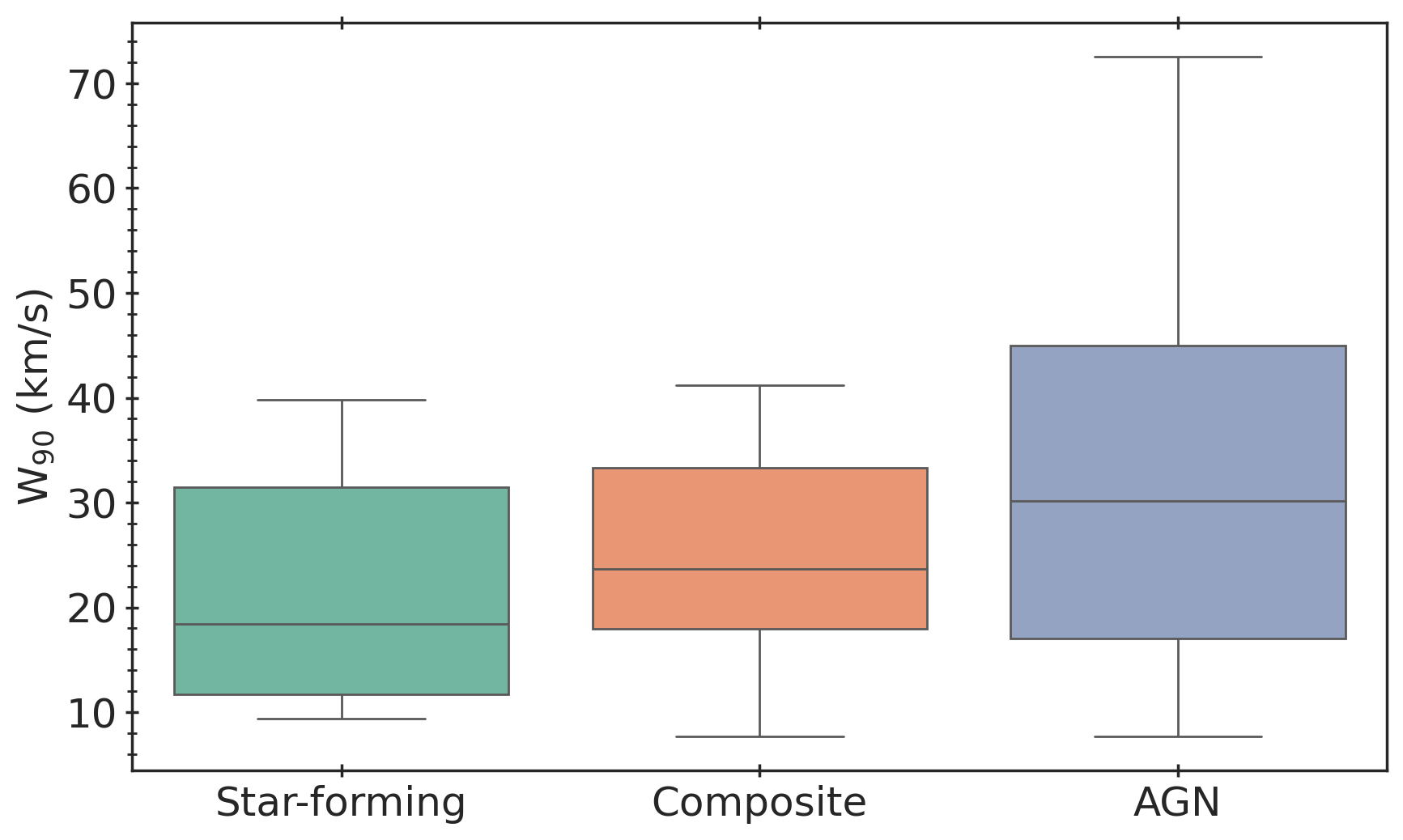}
     \end{subfigure}
     \begin{subfigure}[b]{0.501\textwidth}
         \centering
         \includegraphics[width=\textwidth]{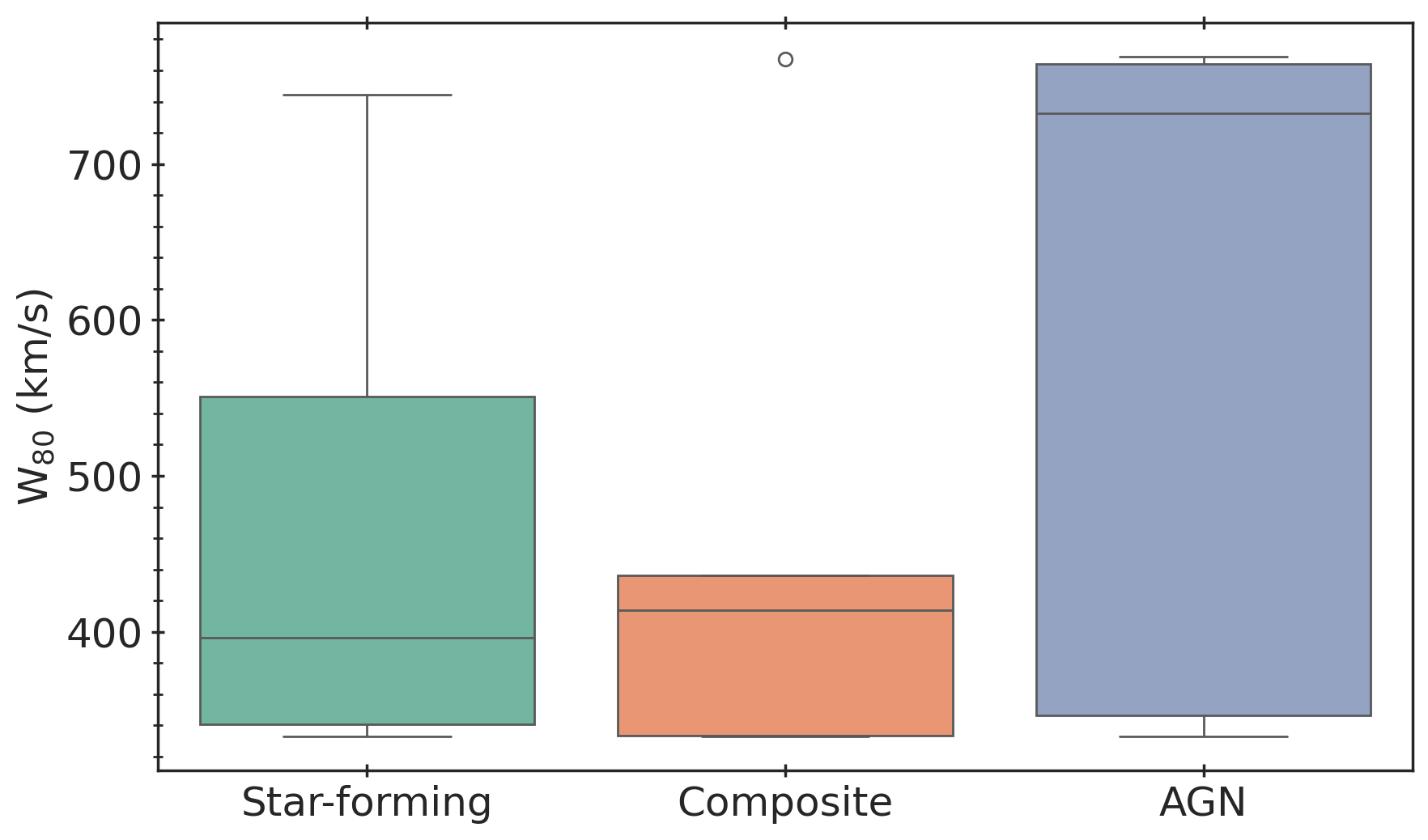}
     \end{subfigure} \\[1ex]
     \begin{subfigure}[b]{0.49\textwidth}
         \centering
         \includegraphics[width=\textwidth]{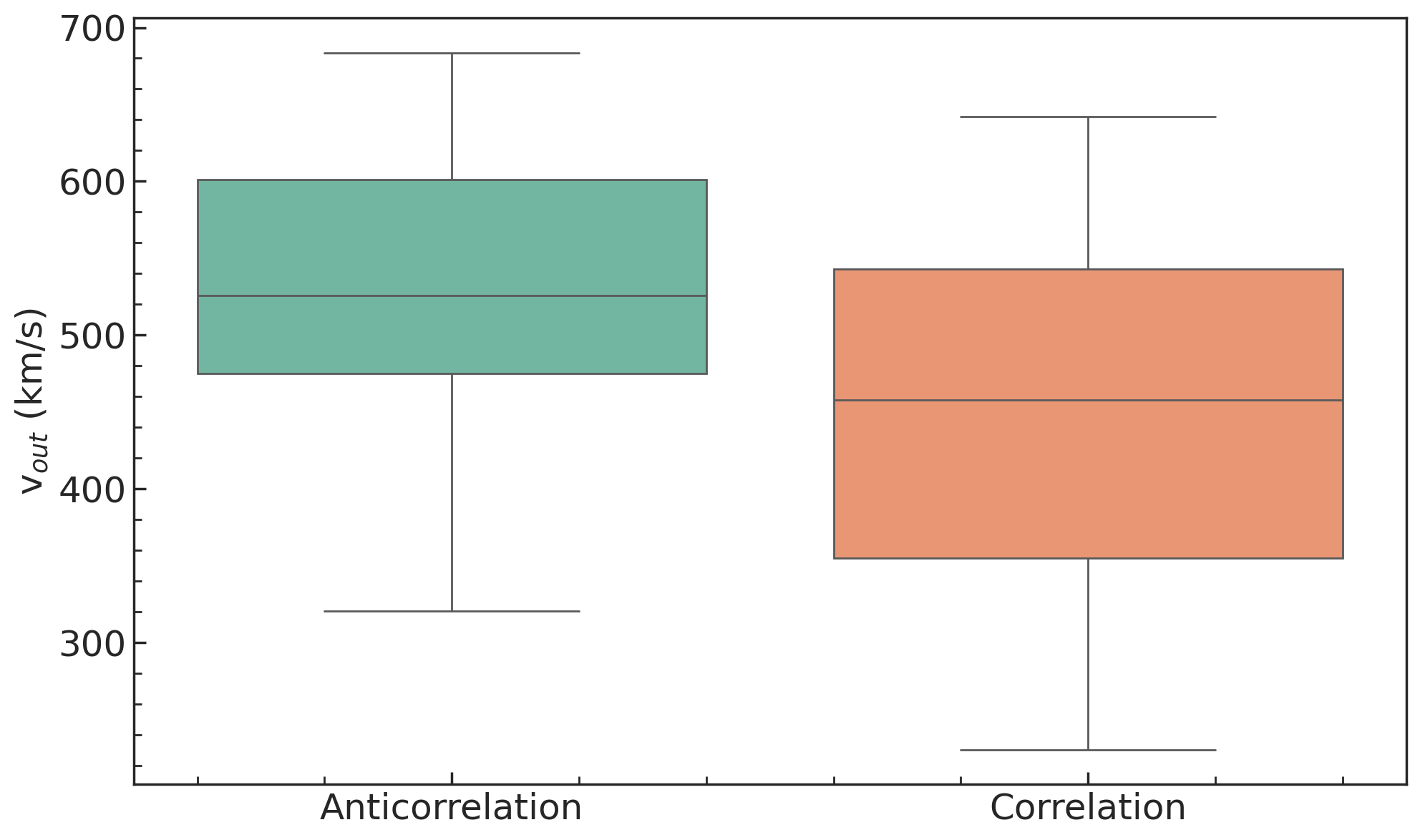}
     \end{subfigure}
     \begin{subfigure}[b]{0.49\textwidth}
         \centering
         \includegraphics[width=\textwidth]{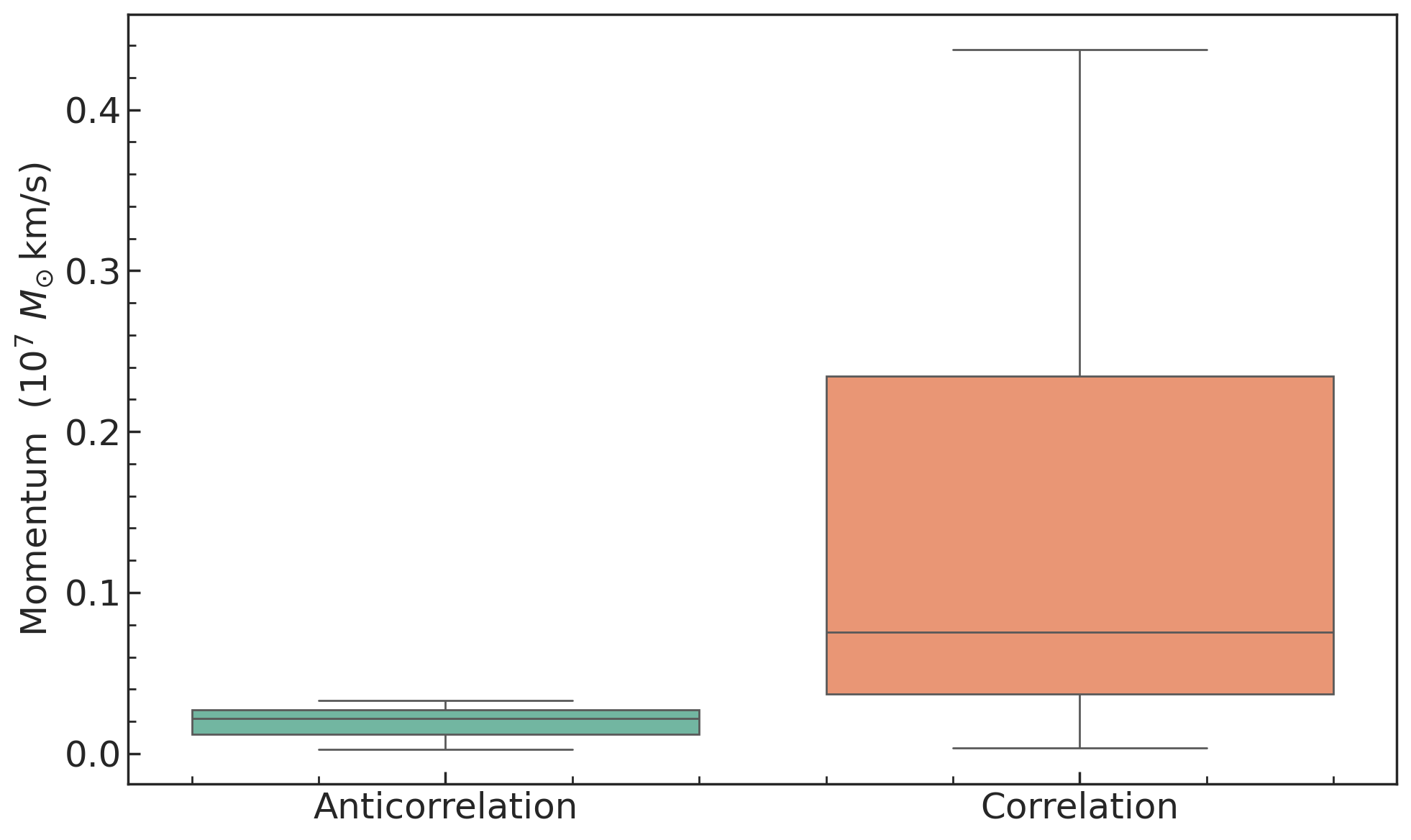}
     \end{subfigure} 
    \caption{Top panel shows a set of box plots comparing a parameter across three galaxy nuclear types: SF, Composite, and AGN. The boxes represent the interquartile range (25th–75th percentiles), the horizontal line denotes the median, the whiskers extend to the most extreme data points within 1.5× the IQR, and open circles represent outliers beyond this range. \textit{(Top left; 22 candidate-outflow galaxies)} Distribution of the asymmetry parameter $W_{90}$ for different nuclear regions, indicating increasing median values from SF to AGN-host galaxies. \textit{(Top right; 22 candidate-outflow galaxies)} Distribution of the broad H$\alpha$ velocity width $W_{80}$, showing broader line profiles in AGN-dominated systems. The bottom panel presents box plots comparing parameters across galaxy correlation types: correlation and anti-correlation. \textit{(Bottom left; 22 candidate-outflow galaxies)} Distribution of the median velocity in the asymmetry regions. \textit{(Bottom right; 11 candidate-outflow galaxies with reliable momentum measurements)} Distribution of the median momentum in the asymmetry regions. Please note that the momentum measurements are available for only 11 galaxies, of which 3 fall in the anticorrelation category.}
    \label{fig:check2}
\end{figure*}

\section{Discussion}\label{sec:discussion}
\subsection{Nuclear Activity and Candidate Galactic Outflows}
The central regions of galaxies act as the primary engines driving various physical processes. As outlined in the previous section, we identified the nuclear regions of galaxies using the BPT diagnostic diagram and classified them into SF, composite, and AGN-dominated types. To further investigate the influence of these nuclear classifications on the kinematic properties, we analyzed the asymmetry parameter $W_{90}$ and the broad H$\alpha$ velocity width $W_{80}$ (Figure~\ref{fig:check2}).

The box plots indicate that AGN-hosting galaxies exhibit higher median asymmetry values and a broader range of velocity widths compared to SF galaxies. The median values (with bootstrap uncertainties) are: AGN ($W_{90}$ = 30.14 $\pm$ 6.61 km/s, $W_{80}$ = 710.60 $\pm$ 201.62 km/s), Composite ($W_{90}$ = 23.70 $\pm$ 5.79 km/s, $W_{80}$ = 373.51 $\pm$ 103.84 km/s), and SF ($W_{90}$ = 18.39 $\pm$ 4.51 km/s, $W_{80}$ = 353.22 $\pm$ 72.14 km/s).

This behavior suggests the presence of AGN-driven outflows that enhance kinematic disturbances and line broadening in the central regions of clusters. These findings are consistent with previous studies reporting elevated velocity dispersions in AGN hosts \citep{2014A&A...562A..21C, 2022A&A...659A.131D, 2023MNRAS.521.3260R}. For example, \citet{2020MNRAS.492.4680W}, in their study of MaNGA galaxies, found that ionized gas outflows in AGN hosts typically display higher velocities and velocity dispersions than winds driven by SF, underscoring the energetic nature of AGN-driven outflows. Furthermore, \citet{2022A&A...659A.131D} analyzed 170 AGN host galaxies and characterized the kinematically disturbed regions in ionized gas, showing that more luminous AGN tend to exhibit larger residual differences between gaseous and stellar velocities. This result indirectly supports the scenario in which more powerful outflows are associated with more active AGN.

Composite galaxies, which exhibit a combination of SF and AGN activity, show intermediate values of $W_{90}$ and $W_{80}$, positioned between those of purely SF- and AGN-dominated populations. This intermediate trend reinforces the interpretation that composite galaxies represent either a transitional evolutionary phase or a coexistence of distinct physical processes.

The increase in median asymmetry and broad velocity width when transitioning from SF to AGN categories is consistent with a greater contribution from AGN activity to the kinematics of the ionized gas. These diagnostics provide insights into the possible connection between nuclear activity and the kinematic properties of our candidate outflows. Moreover, cluster-centric trends reveal that AGN-hosting galaxies are more prevalent in the central regions of galaxy clusters, as illustrated in Figure~\ref{fig:clustercenter}. Their prominence in such high-density environments coincides with more pronounced kinematic asymmetries in these central regions, suggesting a possible link associated with the presence of AGN. This result is consistent with previous observational studies reporting an enhanced AGN fraction toward the central regions of galaxy clusters \citep{2024MNRAS.535..217D}, as well as with simulations that attribute this trend primarily to the higher stellar masses of galaxies residing in cluster cores \citep{2024A&A...683A..57R}.

While previous studies have established the association between AGN activity and enhanced gas kinematics. Our analysis provides a complementary perspective by examining both line-profile asymmetries and broad H$\alpha$ components across different nuclear classifications in a cluster environment. This allows us to explore how the kinematic signatures associated with candidate galactic outflows vary with nuclear activity among galaxies residing in Abell 2199.

We note that only very few star-forming galaxies are found in these dense cluster cores. Along with environmental processes operating in galaxy clusters, AGN-driven outflows may contribute to the suppression of star formation in the central regions of galaxy clusters.

\begin{figure*}[htb!]
     \centering
     \begin{subfigure}[b]{0.32\textwidth}
         \centering
         \includegraphics[width=\textwidth]{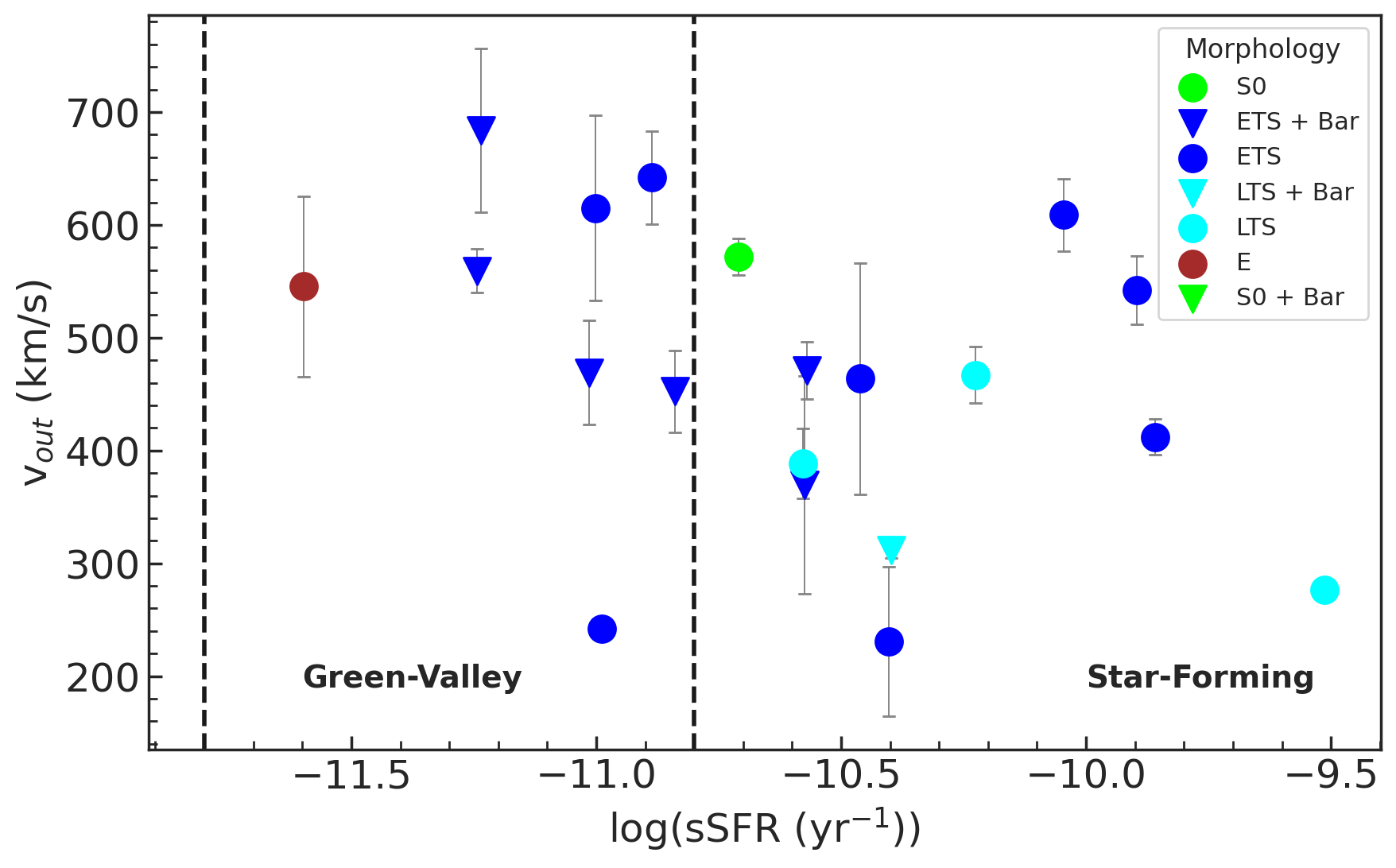}
     \end{subfigure}
     \begin{subfigure}[b]{0.32\textwidth}
         \centering
         \includegraphics[width=\textwidth]{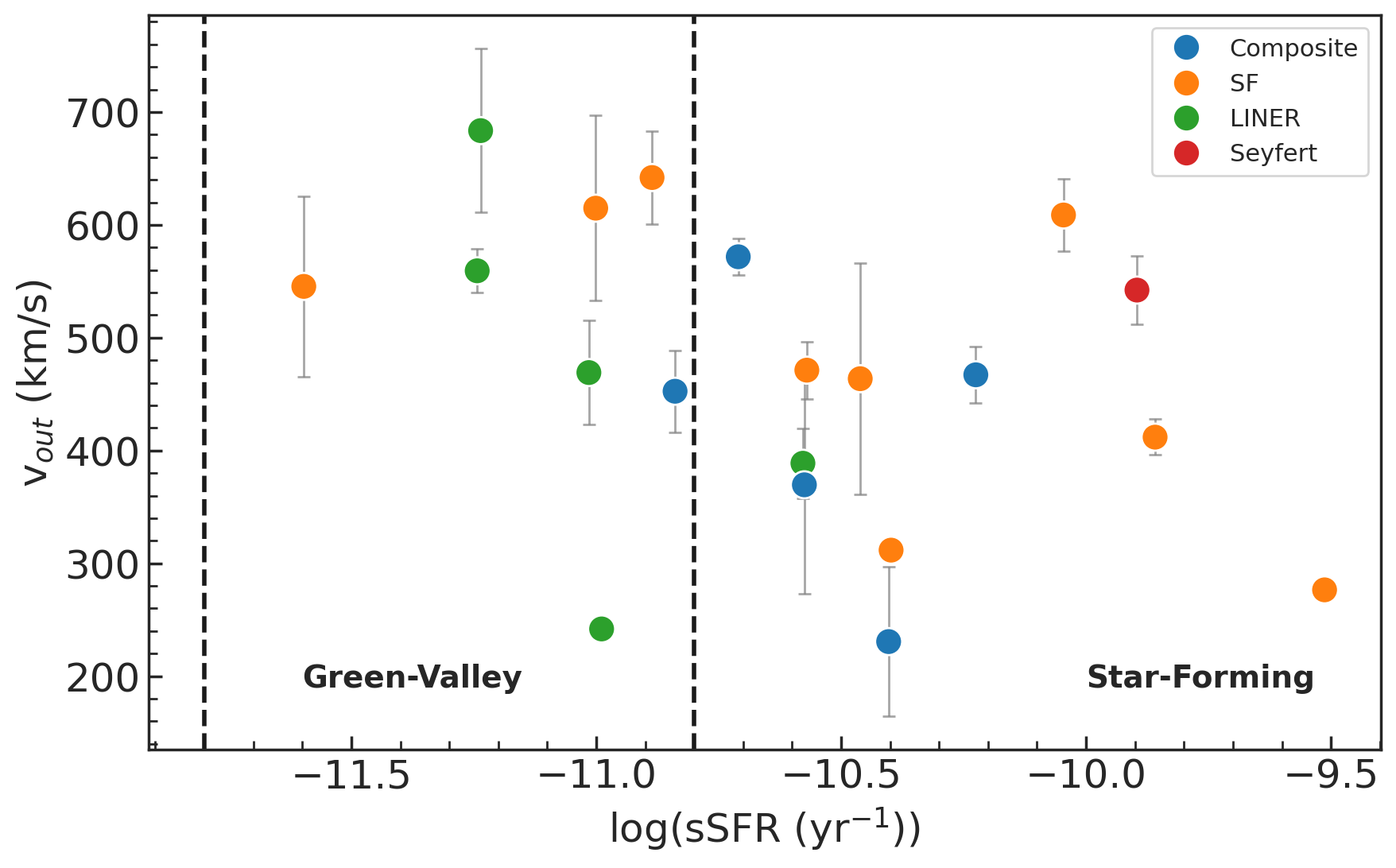}
     \end{subfigure}
     \begin{subfigure}[b]{0.32\textwidth}
         \centering
         \includegraphics[width=\textwidth]{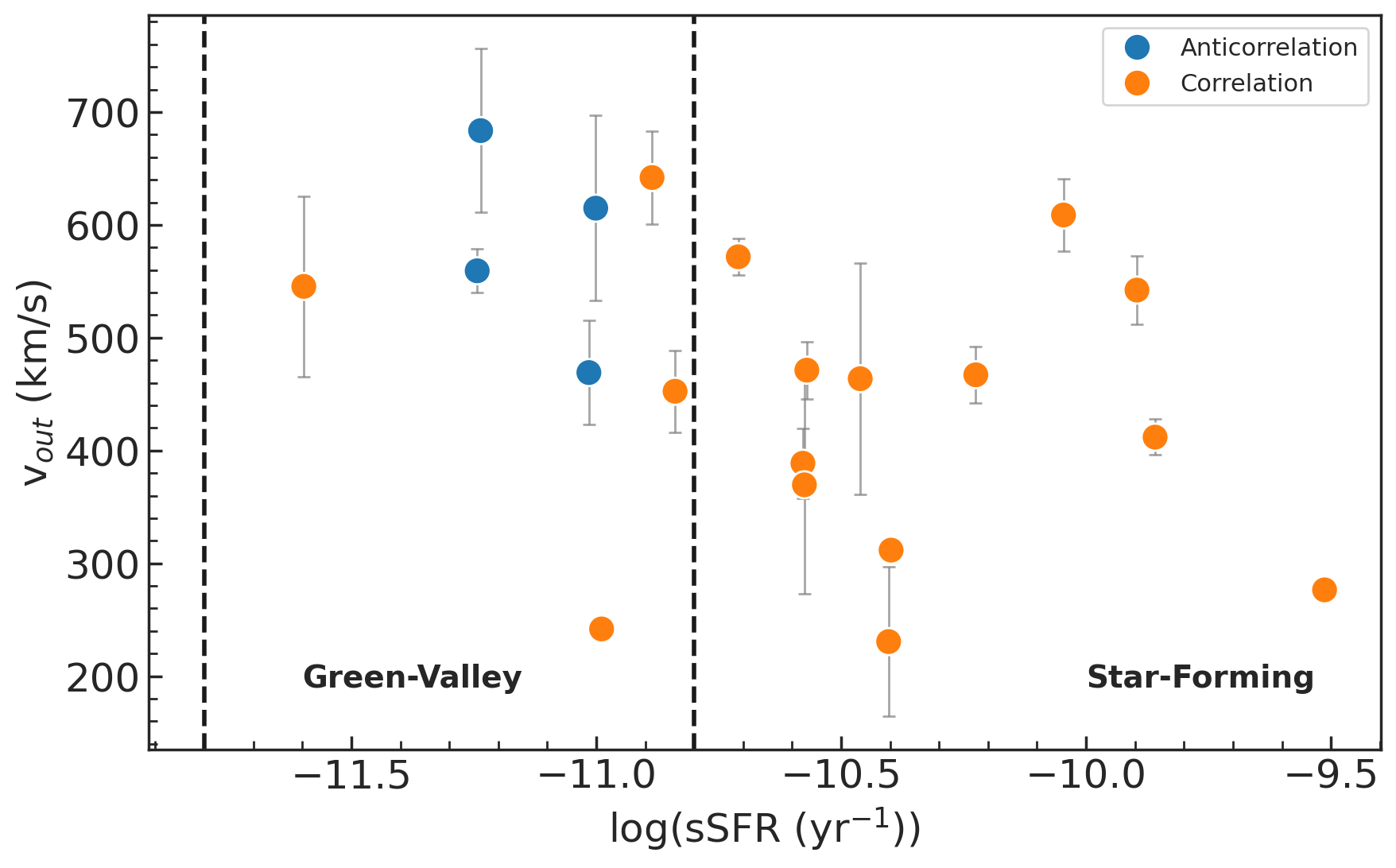}
     \end{subfigure}\\[1ex]
     \begin{subfigure}[b]{0.32\textwidth}
         \centering
         \includegraphics[width=\textwidth]{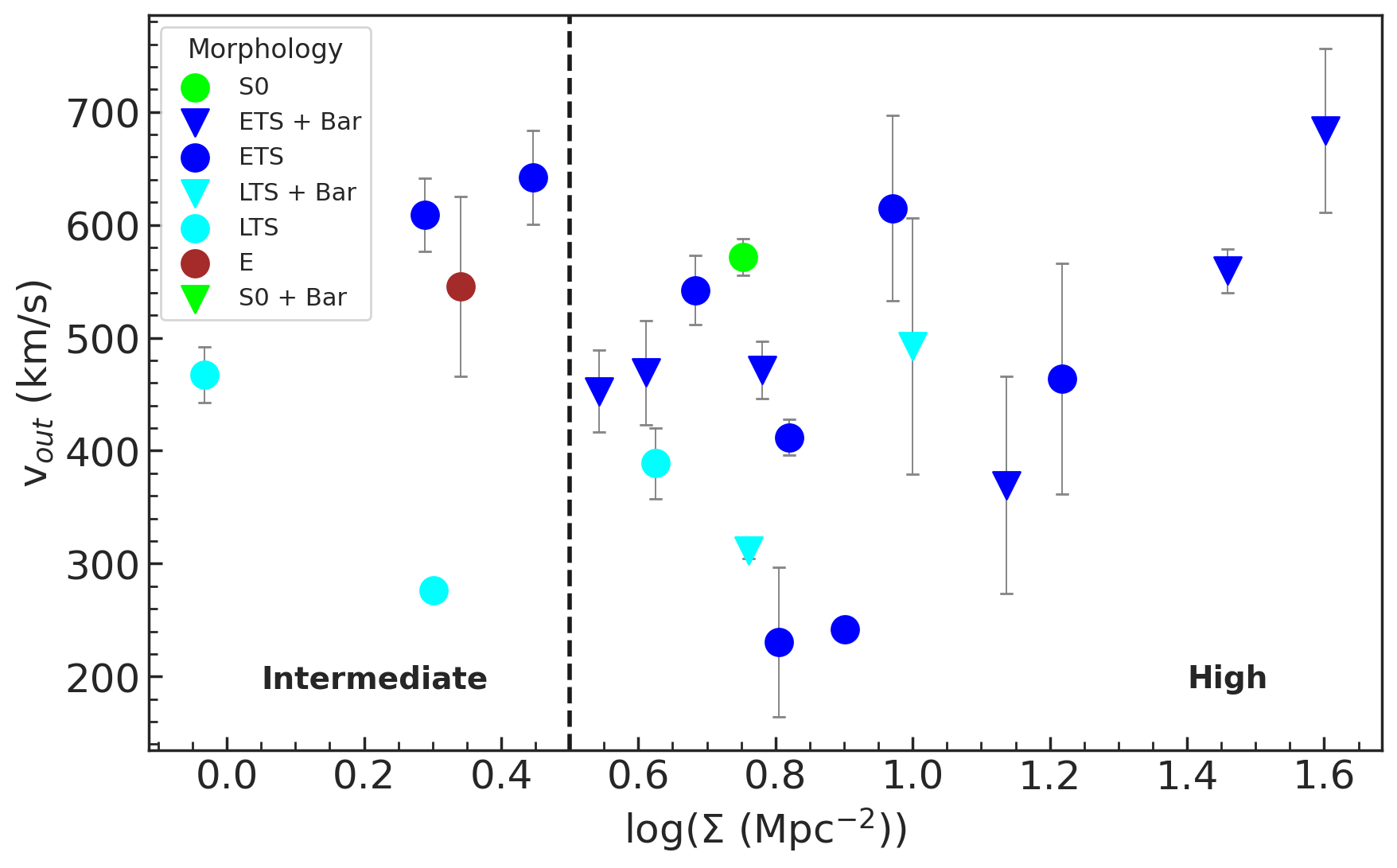}
     \end{subfigure}
     \begin{subfigure}[b]{0.32\textwidth}
         \centering
         \includegraphics[width=\textwidth]{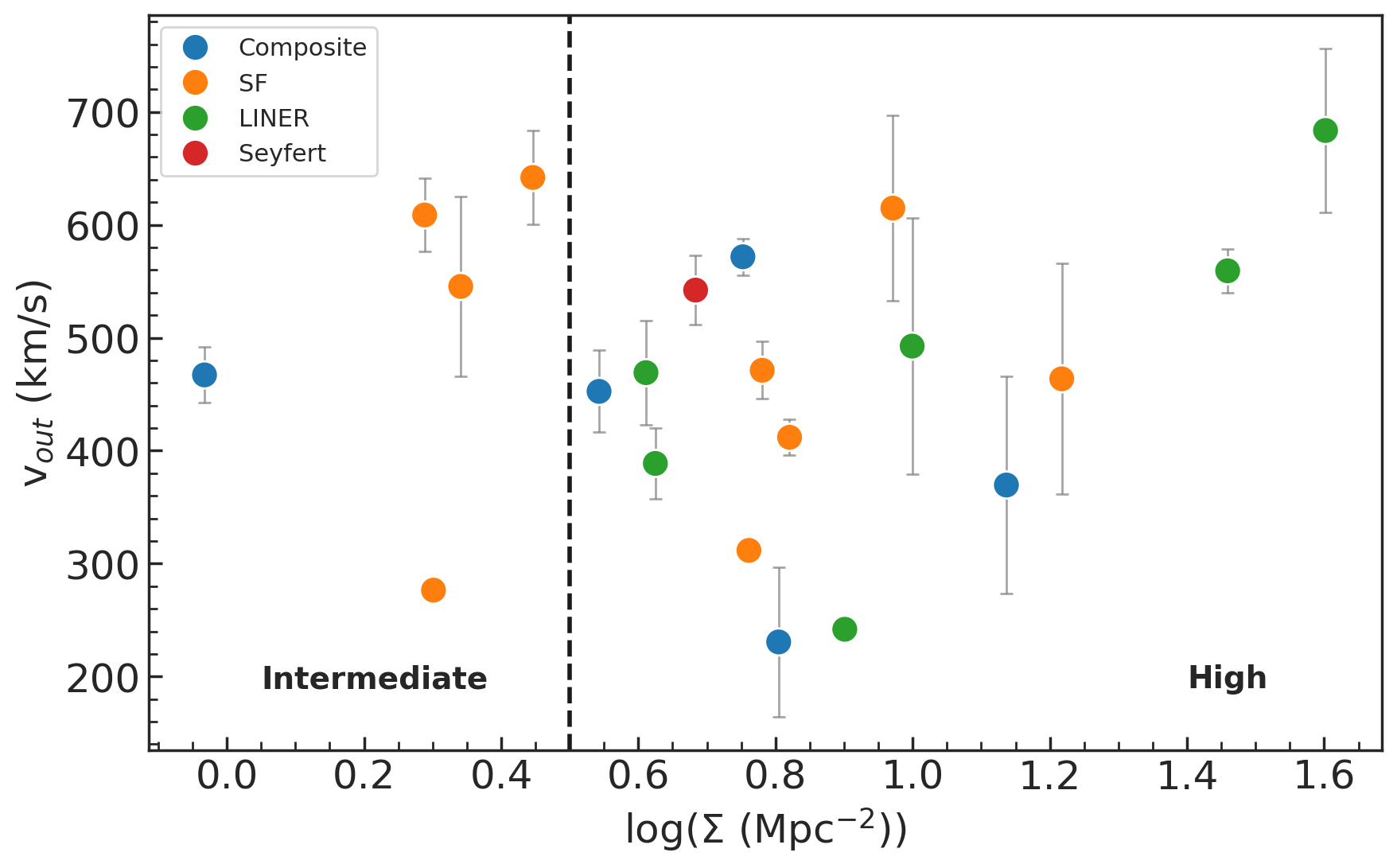}
     \end{subfigure}
     \begin{subfigure}[b]{0.32\textwidth}
         \centering
         \includegraphics[width=\textwidth]{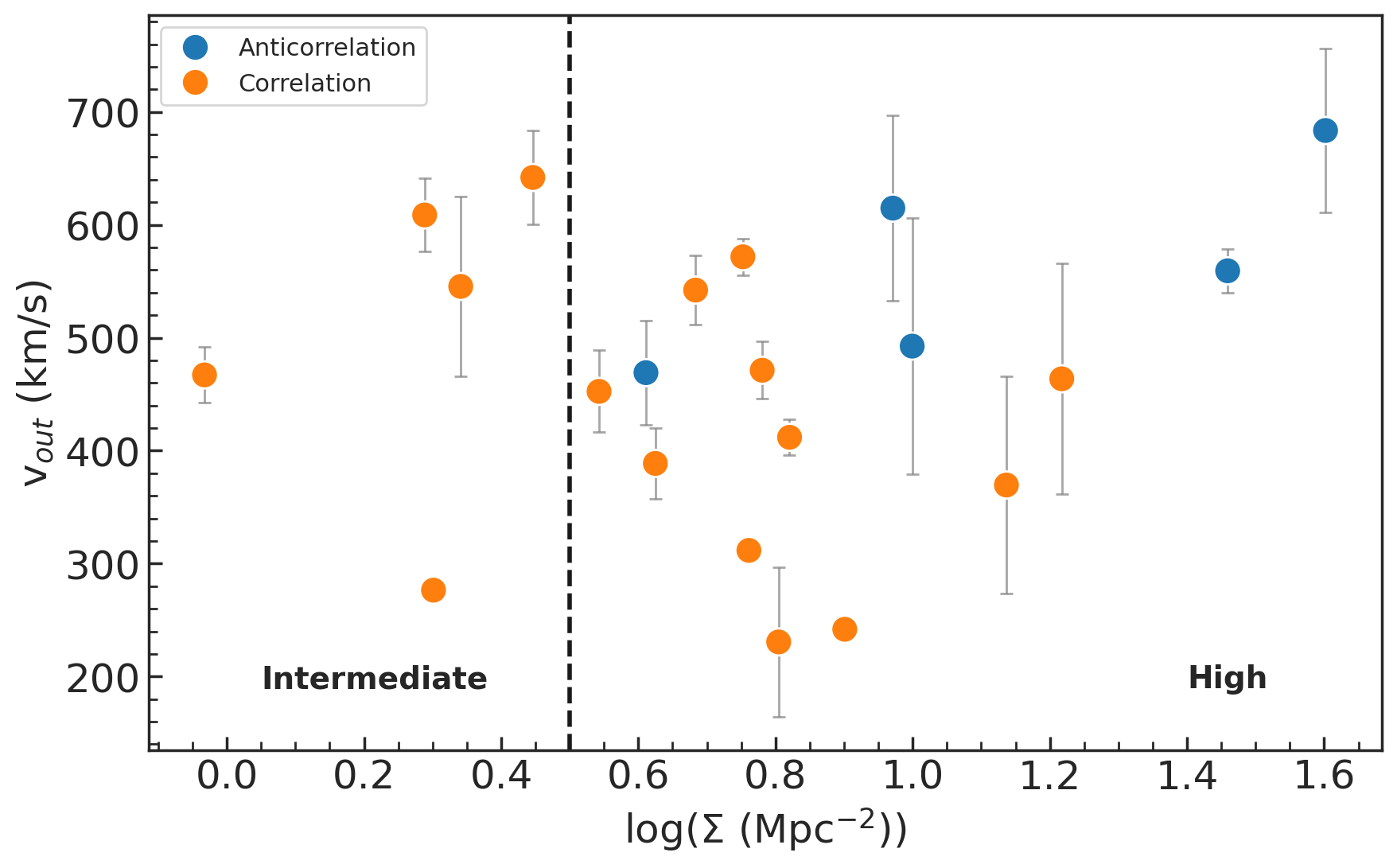}
     \end{subfigure}
     \caption{\textit{(Top; 22 candidate-outflow galaxies)} panels show the outflow velocity as a function of sSFR, with markers indicating morphology (left), nuclear activity (center), and correlation type (right). Dashed vertical lines separate the star-forming, green valley, and quenched regions \citep{2014SerAJ.189....1S}. \textit{(Bottom; 22 candidate-outflow galaxies)} panels present the outflow velocity as a function of local environmental density, with markers denoting morphology (left), nuclear activity (center), and correlation type (right). Dashed vertical lines distinguish intermediate- and high-density regions \citep{2006MNRAS.373..469B}. The error bar associated with each galaxy is measured using bootstrap sampling.}
        \label{fig:check}
\end{figure*}

\subsection{Correlation Trends and Their Significance}
In this study, we investigate galaxies that exhibit both correlations and anticorrelations between their ionization ratios and velocity dispersion. Our analysis reveals distinct trends in these two populations. Galaxies showing correlations and asymmetries exhibit signatures that can be associated with outflow phenomena, displaying elevated ionization ratios together with high velocity dispersions, similar to those observed in AGN- or SF-driven outflows. Such a positive correlation can arise when shocks and turbulence associated with SF/AGN feedback simultaneously enhance the ionization state of the gas and broaden the emission-line profiles. The coupling between ionization and velocity dispersion therefore provides evidence that the disturbed gas is physically associated with shock activity or feedback processes, making these galaxies possible candidates for galactic outflows.

Such signatures are consistent with recent studies of nearby Virgo cluster galaxies, including the MAUVE survey of NGC 4383 and NGC 4064, which reveal ionized gas outflows driven by stellar feedback, as well as earlier work on the galactic wind in NGC 4569 \citep{2024MNRAS.530.1968W, 2026ApJ...996L..40A, 2006A&A...447..465C}.

Conversely, anticorrelated galaxies present an intriguing case: despite exhibiting high ionization ratios, they display comparatively lower velocity dispersions. This trend suggests that these systems are primarily ionizing their surrounding medium rather than driving significant mass outflows, although the limited sample prevents a firm conclusion. This interpretation arises from our analysis of SF and AGN spaxels in the ionization-ratio–velocity-dispersion diagrams, as discussed in Section~\ref{sec:2}.

We further examined the relationship between velocity and momentum in asymmetric regions using a box plot (Figure~\ref{fig:check2}). The results indicate that anticorrelated galaxies exhibit high velocities but relatively low momentum, whereas correlated galaxies display a strong positive relationship between the two parameters. This result is consistent with our interpretation that anticorrelated galaxies may have a stronger ionization signature relative to their associated mass ejection. Although the limited sample size prevents drawing firm statistical conclusions, these trends provide useful indications for further investigation.

Our findings on anticorrelated galaxies, which exhibit high ionization but lower mass outflow rates, are consistent with several previous studies. \cite{2018ApJ...868...14S} demonstrated in their investigation of nearby Type 2 quasars (QSO2s) that ionizing radiation can extend significantly into the Extended Narrow-Line Regions (ENLRs), showing that ionization effects reach well beyond the nuclear regions. In a complementary result, \cite{2021MNRAS.500.1491T} found that many QSO2s display extended [O\,{\sc iii}] emission but relatively compact outflow regions, indicating a spatial decoupling between ionization and kinematic signatures. Further support is provided by the study of red geyser galaxies by \cite{2018ApJ...869..117R}, who identified a population of quiescent systems hosting large-scale ionized winds that are relatively weak in mass outflow but exhibit strong AGN-driven ionization signatures. Together, these studies provide context for our interpretation that some galaxies primarily influence their surroundings through ionization rather than high-velocity mass outflows, consistent with the behavior of our anticorrelated population. However, this interpretation should be treated with caution, given the limited sample size, and more spatially resolved studies are needed to better understand the underlying physical mechanisms in these galaxies. 

By identifying both correlated and anticorrelated ionization-ratio--velocity-dispersion trends within the same cluster sample, our study reveals distinct behaviors among these populations. Elevated gas ionization can be associated with markedly different kinematic properties. This extends previous findings based on individual galaxies and specific outflow populations. 

\subsection{Correlation with Star Formation and Environment}
The relationship between galactic outflow velocities, the sSFR, and the local environmental density, as illustrated in the Figure \ref{fig:check} and listed in Table~\ref{tab:sample} for reference, provides insights into the possible mechanisms associated with the observed candidate galactic outflow properties. Figure \ref{fig:check} shows the outflow velocity as a function of sSFR and local environmental density, with markers indicating morphology, nuclear region, and correlation type. However, no significant dependence of outflow velocities on galaxy morphology is found, as the sample is dominated by spiral galaxies. 

We find that galaxies in the green valley exhibit higher median outflow velocities (534.4$\pm$52.1 $km\,s^{-1}$) than star-forming galaxies (419.9$\pm$44.9 $km\,s^{-1}$), while the star-forming population shows a larger scatter in outflow velocities. We performed a Kolmogorov-Smirnov (KS) test, yielding D=0.46 ($p=0.214$), indicating that the difference between the two distributions is not statistically significant. A tentative trend is observed near the boundary between the green valley and star-forming regions. These galaxies include star-forming, LINER, and composite types, with the majority being LINERs and composites. This tentative trend is consistent with scenarios in which powerful feedback events—such as those driven by AGN activity or by intense, cumulative stellar feedback—play a dominant role in expelling gas and thereby quenching SF \citep{2014A&A...562A..21C, 2017A&A...601A.143F}.

Galaxies in intermediate and high-density environments exhibit scattered outflow velocities, indicating a range of outflow properties across different local environments \citep{2017ApJ...844...48P, 2020MNRAS.491.4462D}. All AGN-hosting galaxies in our sample are located within these dense environments, and their fraction increases toward the cluster center. This result is in agreement with \citet{2021ApJ...922L..17M, 2011MNRAS.418.2043E, 2024MNRAS.528.5864B}, who showed that galaxy interactions can trigger AGN activity, with the highest AGN fractions observed among galaxies experiencing the strongest interactions. Hydrodynamic processes, such as ram-pressure stripping, have also been suggested as a mechanism for triggering AGN activity in cluster galaxies \citep{2022ApJ...927..130P}. This may contribute to the higher incidence of AGNs observed in these regions. Furthermore, \citet{2024MNRAS.535..217D} reported a pronounced increase in the fraction of radio AGN toward the cluster center, further emphasizing the environmental dependence of AGN activity.

Anticorrelated galaxies are preferentially found in dense environments. The observed anticorrelation, characterized by high ionization and low velocity dispersion, suggests ionization without significant bulk kinematic disturbance. Such a signature is consistent with extended, low-momentum ionized gas, as seen in red geysers, retired galaxies, and galaxies hosting low-level AGN activity, where the ionized gas remains kinematically quiescent. In our sample, they are mostly located in the green valley regime. This may indicate an association between the anticorrelated population and processes linked to the suppression of star formation. On the other hand, the correlated galaxies are predominantly star-forming and also reside in relatively dense environments, where their kinematic and ionization properties may support or even enhance ongoing star formation. 

A previous study of the same parent sample in Abell 2199 \citep{2026arXiv260528758W} showed that group galaxies preferentially occupy high-density environments, whereas isolated galaxies are more commonly associated with intermediate-density environments. Although the present MaNGA subsample is relatively small, the observed outflow velocities show variation across different local environmental conditions, motivating further investigation with larger samples. Our analysis provides insight into how candidate galactic outflows are distributed across different galaxy populations in a cluster environment, using Abell 2199 as a case study. In particular, we explore how the star formation activity and local environment of host galaxies are related to their candidate outflow properties.

Although a direct comparison with a mass- and morphology-matched MaNGA field sample is beyond the scope of the present work, we compare the properties of our candidate outflows with previous IFU studies. Converting our measured $W_{80}$ values to the equivalent broad-component velocity dispersion ($\sigma = W_{80}/2.563$) yields median values of approximately 138, 146, and 277 km$\,$s$^{-1}$ for the star-forming, composite, and AGN galaxies, respectively. These values are comparable to those reported by \citet{2021MNRAS.503.5134A}, who measured the broad-component velocity dispersion of $\sigma \sim$ 120--310 km$\,$s$^{-1}$ (median 183 km$\,$s$^{-1}$) for MaNGA DR15 galaxies, consistent with both nearby and high-redshift outflows. Furthermore, applying the scaling relation of \citet{2021MNRAS.503.5134A}, we find that the ionized mass outflow rate in our sample scales approximately linearly with the star formation rate, yielding a best-fitting slope of 1.18$\pm$0.60  for the nine galaxies with reliable measurements. This is consistent with the nearly linear dependence reported by \citet{2021MNRAS.503.5134A}, with uncertainties. Although these comparisons do not replace a dedicated matched field control sample, they demonstrate that the kinematic and scaling properties of our candidate outflows are broadly consistent with those reported for galactic winds in previous IFU studies.

\section{Summary}
We investigated candidate galactic outflows in MaNGA galaxies belonging to the galaxy cluster Abell~2199 using a progressive multi-stage selection based on the emission line diagnostics and kinematic analysis. The initial ionization--velocity dispersion (log([N\,\textsc{ii}]/H$\alpha$)--$\sigma_{H\alpha}$) is used to identify galaxies with ionized gas that may host galactic outflows, while subsequent asymmetry parameter ($W_{90}$) and broad H$\alpha$-component ($W_{80}$) analyses progressively refined the sample to the candidate outflow galaxies.

Abell~2199 hosts a total of 578 member galaxies, of which 102 have MaNGA IFU observations suitable for investigating candidate galactic outflows. In the parent sample, 40 host AGN ($\sim$7.0\%) and 44 are classified as composite ($\sim$7.6\%). Among these, only 28 (17 AGN and 11 composite) have suitable MaNGA IFU data available and satisfy our selection criteria, and are therefore included in the 102 MaNGA galaxy analysis sample. We analyzed individual spaxels in each galaxy using BPT diagrams, classifying the regions as star-forming, AGN-like, or composite. For each class, we examined how the [N\,\textsc{ii}]/H$\alpha$ line ratio relates to the H$\alpha$ velocity dispersion. Galaxies exhibiting significant correlations or anticorrelations are identified as candidate galaxies with disturbed ionized gas. A positive correlation can indicate shock excitation or disturbed gas associated with AGN/SF feedback, whereas an anticorrelation may indicate a different ionization–kinematic regime. Both trends indicate disturbed gas and motivate further investigation through subsequent kinematic diagnostics.

In galaxy clusters, these diagnostics are particularly valuable. External mechanisms, such as ram-pressure stripping or tidal interactions, can alter the gas kinematics without necessarily producing ionization signatures detectable with BPT diagrams \citep{2019MNRAS.484.2212F, 2022MNRAS.511.5180P}. By focusing on galaxies that exhibit a correlation or anticorrelation among BPT-classified spaxels, we selected galaxies in which ionization and velocity dispersion are physically connected. Such cases are therefore selected for further analysis, since this coupling makes them promising candidates for hosting galactic outflows.

Applying the ionization--velocity dispersion diagnostic reduced the initial sample of 102 MaNGA galaxies to 41 galaxies with disturbed ionized gas. Among these, 26 exhibit a correlation, 13 an anticorrelation, and 2 both. Subsequent asymmetry analysis further refined the sample to 35 galaxies, while the detection of a broad H$\alpha$ emission component identified 22 galaxies as candidate outflow galaxies. Among the 102 MaNGA galaxies, these comprise 10 star-forming (9.8\%), 7 AGN (6.9\%), and 5 composite galaxies (4.9\%). Since the present study is based on a single dynamically active cluster, the fractions reported should be regarded as characteristic of the candidate-outflow population in Abell 2199 and should not be interpreted as evidence for an enhancement relative to the field. Quantitative outflow properties, including the mass outflow rate, velocity, momentum, and energy ejection rate, could be measured for 11 of these galaxies.

Our main findings are:

\begin{itemize}
    \item The fraction of AGN is higher toward the cluster center, and galaxies exhibiting an anticorrelation are also located closer to the center. This is consistent with the possibility that AGN activity is influenced by environmental factors.
    \item The asymmetries show considerable scatter across cluster-centric distances, without a clear radial trend. The mass outflow rate, momentum, and energy ejection rate exhibit relatively high values at intermediate radii, although this apparent enhancement is driven mainly by two measurements and should be interpreted with caution. This tentative behavior coincides with the location of the transition region between star-forming and quenched galaxies.
    \item Asymmetries are found to be more frequent in AGN-hosting galaxies than in star-forming galaxies, with composite galaxies exhibiting intermediate values. This indicates a sequence of increasing asymmetries and velocity widths from star-forming to AGN-hosting galaxies. In addition, AGN display systematically broader velocity widths.
    \item Galaxies exhibiting an anticorrelation appear to be associated with enhanced ionization without expelling significant mass, as they possess substantially lower momentum compared to galaxies showing a positive correlation. However, given the limited sample size, this interpretation should be considered tentative and requires confirmation with larger samples.
    \item Higher outflow velocities are observed in the green valley region. Outflow velocities tend to be higher near the boundary of green valley and star-forming regions, which are typically classified as LINERs and composites, and are preferentially located in dense environments.
\end{itemize}

Our results provide a case study of candidate galactic outflows in the dynamically active environment of Abell 2199. This study highlights the possible connections between nuclear activity, gas kinematics, and cluster-centric location. However, this work is based on a single cluster and lacks a matched field control sample; the specific influence of the cluster environment on galactic outflows cannot be established from the present analysis. Future comparisons with a larger cluster sample and a mass- and morphology-matched field sample will be essential to address this question.

\begin{acknowledgments}
We thank the anonymous referee for thoughtful comments and suggestions that significantly improved the presentation and focus of this work. MD and SB acknowledge the support of the Science and Engineering Research Board (SERB) Core Research Grant CRG/2022/004531 and the Department of Science and Technology (DST) grant DST/WIDUSHIA/PM/2023/25(G) for this research. Funding for the Sloan Digital Sky Survey IV has been provided by the Alfred P. Sloan Foundation, the U.S. Department of Energy Office of Science, and the Participating Institutions. SDSS-IV acknowledges support and resources from the Center for High-Performance Computing at the University of Utah. The SDSS web site is www.sdss.org. SDSS-IV is managed by the Astrophysical Research Consortium for the Participating Institutions of the SDSS Collaboration including the Brazilian Participation Group, the Carnegie Institution for Science, Carnegie Mellon University, the Chilean Participation Group, the French Participation Group, Harvard-Smithsonian Center for Astrophysics, Instituto de Astrof\'isica de Canarias, The Johns Hopkins University, Kavli Institute for the Physics and Mathematics of the Universe (IPMU) / University of Tokyo, Lawrence Berkeley National Laboratory, Leibniz Institut f\"ur Astrophysik Potsdam (AIP), Max-Planck-Institut f\"ur Astronomie (MPIA Heidelberg), Max-Planck-Institut f\"ur Astrophysik (MPA Garching), Max-Planck-Institut f\"ur Extraterrestrische Physik (MPE), National Astronomical Observatories of China, New Mexico State University, New York University, University of Notre Dame, Observat\'ario Nacional / MCTI, The Ohio State University, Pennsylvania State University, Shanghai Astronomical Observatory, United Kingdom Participation Group, Universidad Nacional Aut\'onoma de M\'exico, University of Arizona, University of Colorado Boulder, University of Oxford, University of Portsmouth, University of Utah, University of Virginia, University of Washington, University of Wisconsin, Vanderbilt University, and Yale University. This research has made use of NASA's Astrophysics Data System (ADS), SIMBAD database and the NASA/IPAC Extragalactic Database (NED).
\end{acknowledgments}

\software{Topcat \citep{2005ASPC..347...29T}, Matplotlib \citep{Hunter:2007}, NumPy  \citep{harris2020array}, Seaborn \citep{Waskom2021}}

\bibliographystyle{aasjournalv7}
\bibliography{sample701}



\end{document}